\documentclass[10pt,aps,pra,superscriptaddress]{revtex4-2}
\usepackage{fullpage}
\usepackage{multirow}

\usepackage{amssymb,amsmath,physics,slashed}
\usepackage{graphicx}
\usepackage[dvipsnames]{xcolor}
\usepackage{verbatim,hyperref}
\hypersetup{
    colorlinks=true,    
    linkcolor=blue,     
    citecolor=blue,     
    urlcolor=blue       
}
\allowdisplaybreaks
\renewcommand{\eqref}[1]{Eq.~(\ref{#1})}

\newcommand{\tabref}[1]{Table~\ref{#1}}

\newcommand{\diag}[1]{{\text{diag}\qty(#1)}}

\definecolor{lred}{rgb}{1., 0.259, 0.055}
\definecolor{lgreen}{rgb}{0.341, 0.616, 0.110}
\definecolor{lblue}{rgb}{0., 0.271, 0.525}
\def\wsp{{\hphantom{0}}}

\def\one{{[1]}}
\def\two{{[2]}}
\def\three{{[3]}}
\def\four{{[4]}}
\def\sixteen{{[16]}}
\def\ponetwo{{(12)}}
\def\pone{{(1)}}
\def\ptwo{{(2)}}

\def\n{{\text{n}}}
\def\NOPAIR{{\text{NP}}}
\def\nopair{{\text{np}}}

\def\inst{{\text{I}}}

\def\DCB{{\text{DCB}}}
\def\C{{\text{C}}}

\def\T{{\text{T}}}

\def\Eh{E_\text{h}}

\def\iim{{\mathrm{i}}}
\def\epsi{{\varepsilon}}

\def\hAcal{{\hat{\mathcal{A}}}}
\def\Ecal{{\mathcal{E}}}
\def\Kcal{{\mathcal{K}}}
\def\Lcal{{\mathcal{L}}}
\def\Mcal{{\mathcal{M}}}
\def\Ocal{{\mathcal{O}}}
\def\Pcal{{\mathcal{P}}}
\def\hPcal{{\hat{\mathcal{P}}}}

\def\hScal{{\hat{\mathcal{S}}}}
\def\Ucal{{\mathcal{U}}}

\def\bzero{{\boldsymbol{0}}}
\def\bA{{\boldsymbol{A}}}

\def\bb{{\boldsymbol{b}}}

\def\be{{\boldsymbol{e}}}

\def\bI{{\boldsymbol{I}}}

\def\bP{{\boldsymbol{P}}}
\def\bp{{\boldsymbol{p}}}
\def\bR{{\boldsymbol{R}}}
\def\br{{\boldsymbol{r}}}
\def\bS{{\boldsymbol{S}}}

\def\balpha{{\boldsymbol{\alpha}}}

\def\bsigma{{\boldsymbol{\sigma}}}
\def\bnabla{{\boldsymbol{\nabla}}}

\def\wsp{{\color{white}0}}

\def\zero{{(0)}}
\def\one{{[1]}}
\def\two{{[2]}}
\def\three{{[3]}}
\def\four{{[4]}}
\def\sixteen{{[16]}}
\def\ponetwo{{(12)}}
\def\pone{{(1)}}
\def\ptwo{{(2)}}

\def\n{{\text{n}}}
\def\NOPAIR{{\text{NP}}}
\def\nopair{{\text{np}}}

\def\inst{{\text{I}}}

\def\DCB{{\text{DCB}}}
\def\C{{\text{C}}}

\def\T{{\text{T}}}

\def\Eh{{E_\text{h}}}

\def\iim{{\mathrm{i}}}
\def\epsi{{\varepsilon}}

\def\hAcal{{\hat{\mathcal{A}}}}
\def\Ecal{{\mathcal{E}}}
\def\Kcal{{\mathcal{K}}}
\def\Lcal{{\mathcal{L}}}
\def\Mcal{{\mathcal{M}}}
\def\Ocal{{\mathcal{O}}}
\def\Pcal{{\mathcal{P}}}
\def\hPcal{{\hat{\mathcal{P}}}}

\def\hScal{{\hat{\mathcal{S}}}}
\def\Ucal{{\mathcal{U}}}

\def\bzero{{\boldsymbol{0}}}
\def\bA{{\boldsymbol{A}}}

\def\bb{{\boldsymbol{b}}}

\def\be{{\boldsymbol{e}}}

\def\bP{{\boldsymbol{P}}}
\def\bp{{\boldsymbol{p}}}
\def\bR{{\boldsymbol{R}}}
\def\br{{\boldsymbol{r}}}
\def\bS{{\boldsymbol{S}}}

\def\balpha{{\boldsymbol{\alpha}}}

\def\bsigma{{\boldsymbol{\sigma}}}
\def\bnabla{{\boldsymbol{\nabla}}}

\begin{document}

\title{
    Relativistic recoil corrections for the helium atom from no-pair Dirac-Coulomb-Breit computations
}

\author{\'Ad\'am Nonn}
\author{\'Ad\'am Margócsy}
\author{Edit M\'atyus} 
\email{edit.matyus@ttk.elte.hu}
\affiliation{
  MTA–ELTE Lendület `Momentum' Molecular Quantum electro-Dynamics Research Group, Institute of Chemistry, Eötvös Loránd University, Pázmány Péter sétány 1/A, Budapest, H-1117, Hungary
}

\date{23 December 2026}

\begin{abstract}
\noindent
We formulate the nuclear recoil correction for atoms as a relativistic diagonal Born–Oppenheimer correction (DBOC) to the clamped-nucleus electronic energy. 
Starting from an $(N+1)$-fermion no-pair Dirac–Coulomb–Breit (DCB) Hamiltonian, we apply a Foldy–Wouthuysen transformation to the nucleus and retain terms up to first order in the electron-to-nucleus mass ratio, $m/M$. 
The nuclear-spin-independent part of the recoil operator comprises the nuclear kinetic energy and an electron–nucleus Breit interaction term.
The relativistic DBOC is evaluated using explicitly correlated Gaussian electronic wave functions obtained from the variational solution of the two-electron no-pair DCB equation in the nuclear Coulomb field. 
A relativistic generalization of Drachman’s regularization technique substantially improves the basis-set convergence of the nuclear kinetic energy expectation value, allowing the DBOC to be converged to 10–11 significant digits for the $1\ ^1S_0$, $2\ ^1S_0$, and $2\ ^3S_1$ states of helium. 
The dependence of the DBOC on the fine-structure constant is investigated numerically, allowing for comparison with non-relativistic quantum electrodynamics (nrQED) results. 
The leading-order relativistic recoil corrections obtained in this work agree with the nrQED values to within 1.2~kHz for all three states of $^{4}\mathrm{He}$.
\end{abstract}

\maketitle

\section{Introduction}
\noindent
The no-pair (np) Dirac--Coulomb--Breit (DCB) eigenvalue equation is the starting approximation to the equal-time `slice' of the Salpeter--Sucher wave equation derived from the Bethe--Salpeter propagator equation \cite{SaBe51,Sa52,SuPhD58}. As such, it can be thought of as a fully relativistic reference to relativistic QED (quantum electrodynamics) corrections \cite{MaFeJeMa23,NoMaMa24}. It describes interacting two-fermion systems, \emph{e.g.}, positronium (not considering annihilation), muonium, hydrogen atom (treating the proton as an elementary fermion), or two-electron atoms with the infinite-mass nucleus represented as the external field. Defining the no-pair DCB Hamiltonian $H_\nopair$, it can be written as \cite{SuPhD58,NoMaMa24}:
\begin{align}
    H_\nopair \Phi_\nopair
    =
    \qty[
        \tilde{h}_1^\sixteen
        +
        \tilde{h}_2^\sixteen
        +
        L_{++} V_\inst^\sixteen L_{++}
    ]
    \Phi_\nopair^\sixteen
    =
    E_\nopair \Phi_\nopair
\end{align}
with $\tilde{h}_i^\sixteen$ Dirac Hamiltonians, $V_\inst^\sixteen$ instantaneous Coulomb--Breit interaction, and $L_{++}=L_{1+}L_{2+}$ two-particle positive-energy projection operator. The particles may be bound by a time-independent external field: $\tilde{h}_i=h_i(+U_i)$. In the case of no external fields, projectors are written as $\Lcal$ instead of $L$.

The Born--Oppenheimer (BO) approximation also introduces stationary nuclei, although it arises from an equation describing the motion of all electrons and nuclei \cite{BoOp27}. In this case, nuclear motion can be taken into account after having solved the fixed-nucleus electronic eigenvalue equation via corrections proportional to $\frac{m}{M}$, which derive from the original equation. The correction to the electronic energy is the diagonal BO correction (DBOC).

We strive to develop the theory and implementation for a relativistic DBOC to the no-pair DCB electronic eigenvalue equation aiming at molecular applications. For now, we begin with the simplest case, $S$ ($L=0$) states of the helium atom. In the case of atoms, nuclear motion corrections are known as recoil corrections. While the no-pair DCB electronic wave function is fully relativistic, we consider a non-relativistic point-charge nucleus at first. The correction is therefore expected to include the nuclear kinetic energy $\frac{\bP^2}{2M}$, as well as a Breit potential energy-like term representing the magnetic interaction between the electrons and the nuclear current $Ze\frac{\bP}{M}$. The expectation value is to be taken with the electronic wave function. The required operators can be generated by including the nucleus as an elementary fermion in the no-pair DCB equation (without an external field) and applying a Foldy-Wouthuysen (FW) transformation only to the nucleus.

Helium has been extensively studied by precision spectroscopy experiments, and high-precision theoretical methods, such as non-relativistic QED (nrQED). Therefore, highly precise results are available for comparison, including recoil corrections \cite{Pa06a,Pa06b,YePa10,PaYePa16,PaYePa17,AzBeKo18,PaYePa21b,ClGaAgScMe25}. Mostly adopting the nrQED literature notation, the exact atomic energy is written as a series expansion in the fine-structure constant $\alpha$, and then each term is written as a series expansion in the inverse of the nuclear mass $\frac{m}{M}$ (recoil corrections):
\begin{align}
    E
    &=
    E^{(2)}
    +
    E^{(4)}
    +
    E^{(5)}
    +
    E^{(6)}
    +
    \dots
    \\
    E^{(n)}
    &=
    E_\infty^{(n)}
    +
    E_M^{(n)}
    +
    E_{M^2}^{(n)}
    +
    E_{M^3}^{(n)}
    +
    \dots
\end{align}
such that
\begin{align}
    E^{(n)}
    &\propto
    m \alpha^n
    \;,
    \\
    E_{M^k}^{(n)}
    &\propto
    m \alpha^n
    \qty(\frac{m}{M})^k
    \;,
\end{align}
with $E_\infty^{(n)}=E_{M^0}^{(n)}$ referring to the infinite-nuclear-mass limit. The common system of natural units is used in all equations and formulae with `$\hbar=c=\epsilon_0=1$'.

\section{\texorpdfstring{Theoretical background for $N$-electron atoms}{Theoretical background for N-electron atoms}}
\noindent
In order to investigate nuclear-motion effects in atoms, we consider an atomic no-pair (NP) DCB Hamiltonian with $N$ electrons, and a spin-1/2 nucleus (n) treated as a fermion with mass $M$ and charge $Ze$:
\begin{align}
    H_\NOPAIR
    &=
    \sum_i
    h_i(\bp_i)
    +
    h_\n(\bP)
    +
    \Lcal_\qty{+}
    \big(V_\text{ee} + V_\text{en}\big)
    \Lcal_\qty{+}
\end{align}
with free Dirac Hamiltonians
\begin{align}
    h_i(\bp_i)
    &=
    \beta_i m_i
    +
    \balpha_i \bp_i
    \;,
    \\
    h_\n(\bP)
    &=
    \beta_\n M
    +
    \balpha_\n \bP
    \;,
\end{align}
Coulomb--Breit potential energy operators
\begin{align}
    V_\text{ee}
    &=
    \sum_{i>j}
    \qty(
        \frac{\alpha}{r_{ij}}
        -
        \frac{\alpha}{2r_{ij}}
        \qty[\balpha_i\balpha_j + \frac{(\balpha_i\br_{ij})(\balpha_j\br_{ij})}{r_{ij}^2}]
    )
    \;,
    \\
    V_\text{en}
    &=
    \sum_i
    \qty(
        -\frac{Z\alpha}{r_{i\n}}
        +
        \frac{Z\alpha}{2r_{i\n}}
        \qty[\balpha_i\balpha_\n + \frac{(\balpha_i\br_{i\n})(\balpha_\n\br_{i\n})}{r_{i\n}^2}]
    )
    \;,
\end{align}
where $\br_i$ and $\bR$ are the laboratory-frame position vectors of electron $i$ and the nucleus, $\br_{i\n}=\br_i-\bR$, $r_{i\n}=\abs{\br_{i\n}}$, $\br_{ij}=\br_i-\br_j$, and $r_{ij}=\abs{\br_{ij}}$. The all-particle free positive-energy projection operator is $\Lcal_\qty{+}=\prod_i(\Lcal_{i+})\Lcal_{\n+}$. 
The all-particle no-pair DCB eigenvalue equation is
\begin{align}
    H_\NOPAIR \Psi_\NOPAIR
    =
    E_\NOPAIR \Psi_\NOPAIR
    \;.
\end{align}
Using $\Lcal_\qty{+}\Lcal_\qty{+}=\Lcal_\qty{+}$, $\comm{H_\NOPAIR}{\Lcal_\qty{+}}=0$, and $\Lcal_\qty{+}\Psi_\NOPAIR=\Psi_\NOPAIR$ (considering only positive-energy solutions), the fully positive-energy projected DCB equation is
\begin{align}
    \Lcal_\qty{+} H_\NOPAIR \Lcal_\qty{+}
    \Psi_\NOPAIR
    &=
    E_\NOPAIR \Lcal_\qty{+} \Psi_\NOPAIR
    \\
    \Lcal_\qty{+} H \Lcal_\qty{+}
    \Psi_\NOPAIR
    &=
    E_\NOPAIR \Psi_\NOPAIR
    \label{eq:NP}
\end{align}
with
\begin{align}
    H
    =
    \sum_i
    h_i(\bp_i)
    +
    h_\n(\bP)
    +
    V_\text{ee}
    +
    V_\text{en}
    \;.
\end{align}
We perform a free-particle FW transformation \cite{FoWo50} only for the nucleus
\begin{align}
  U_0 
  =
  \frac{\epsi_\n + M + \beta_\n \balpha_\n \bP}
  {\sqrt{2\epsi_\n(\epsi_\n+M)}}\;, 
  \quad
  \epsi_\n=\sqrt{M^2+\bP^2} \; .
\end{align}
Since $U_0 h_\n U_0^\dagger = \beta_\n \epsi_\n$, the nuclear positive-energy projector transforms exactly as 
\begin{align}
  U_0 \Lcal_{\n+} U_0^\dagger
  =
  U_0 \frac{\epsi_\n + h_\n}{2\epsi_\n} U_0^\dagger  
  =
  \frac{1+\beta_\n}{2} = \Pi_+ \; .
\end{align}
Since $U_0$ commutes with the free-electron projectors, we can apply the FW transformation for the unprojected Hamiltonian $H$ and retain the upper nuclear block, $\Pi_+ U_0 H U_0^\dagger \Pi_+$ between the electronic projectors. 
We identify the nuclear even and odd operators by writing
\begin{align}
    H
    &=
    \sum_i
    h_i(\bp_i)
    +
    V_\text{ee}
    +
    \beta_\n M
    +
    \balpha_\n \bP
    +
    \sum_i
    \qty(
        -\frac{Z\alpha}{r_{i\n}}
        +
        \frac{Z\alpha}{2r_{i\n}}
        \qty[\balpha_i\balpha_\n + \frac{(\balpha_i\br_{i\n})(\balpha_\n\br_{i\n})}{r_{i\n}^2}]
    )
    \nonumber\\
    &=
    \beta_\n M
    +
    \Ecal_\n
    +
    \Ocal_\n
    \nonumber\\
    &=
    h_\n(\bP)
    +
    \Ecal_\n
    +
    \qty(\Ocal_\n - \balpha_\n \bP)
\end{align}
with
\begin{align}
    \Ecal_\n
    &=
    \sum_i
    \qty(h_i(\bp_i) - \frac{Z\alpha}{r_{i\n}})
    +
    V_\text{ee}
    \;,
    \\
    \Ocal_\n - \balpha_\n \bP
    &=
    \sum_i
    \frac{Z\alpha}{2r_{i\n}}
    \qty[\balpha_i\balpha_\n + \frac{(\balpha_i\br_{i\n})(\balpha_\n\br_{i\n})}{r_{i\n}^2}]
    \;.
\end{align}
Using $\epsi_\n=M+\bP^2/(2M)+O(M^{-3})$ for the free nuclear Hamiltonian and $U_0=1+\beta_\n\balpha_\n\bP/(2M) + \order{M^{-2}}$ for the interaction terms, we obtain the nuclear even part up to first order in $1/M$ \cite{FoWo50,BjDrBook64,JeAdBook22},
\begin{align}
    H'
    &=
    \Ecal_\n
    +
    \beta_\n
    \qty(
        M
        +
        \frac{\bP^2}{2M}
        +
        \frac{1}{2M}
        \acomm{\balpha_\n \bP}{\Ocal_\n - \balpha_\n \bP}
    )
    +
    \order{M^{-2}}
    \nonumber\\
    &=
    \Ecal_\n
    +
    \beta_\n
    \qty(
        M
        +
        \frac{\bP^2}{2M}
        +
        \frac{Z\alpha}{2M}
        \sum_i
        \frac{1}{r_{i\n}}
        \qty[\balpha_i + \frac{(\balpha_i\br_{i\n})\br_{i\n}}{r_{i\n}^2}]\bP
        +
        \frac{g_\n Z\alpha}{2M}
        \sum_i
        \frac{1}{r_{i\n}^3}
        \qty(\br_{i\n} \times \balpha_i) \bI_\n
    )
    +
    \order{M^{-2}}
\end{align}
with $\alpha_\n^j\alpha_\n^k=\delta^{jk}+\iim\epsi^{jkl}\Sigma_\n^l$. For the point Dirac nucleus considered here, the nuclear spin operator is $\bI_\n=\boldsymbol{\Sigma}_\n/2$, and $g_\n=2$. The magnetic dipole hyperfine interaction can be generalized phenomenologically by using the corresponding nuclear spin and $g$ factor. Retaining only the nuclear spin-independent terms, we reduce the matrix structure to the upper nuclear block (and subtract the nuclear rest energy, $M$). The resulting effective Hamiltonian is also applicable to the spin-zero nucleus of $^4$He:
\begin{align}
    \bar{H}
    =
    \sum_i
    \qty(h_i(\bp_i) - \frac{Z\alpha}{r_{i\n}})
    +
    V_\text{ee}
    +
    \frac{\bP^2}{2M}
    +
    \frac{Z\alpha}{2M}
    \sum_i
    \frac{1}{r_{i\n}}
    \qty[\balpha_i + \frac{(\balpha_i\br_{i\n})\br_{i\n}}{r_{i\n}^2}]\bP
    \;.
\end{align}

We now introduce the BO separation of the wave function. The original all-particle no-pair equation involves free-particle positive-energy projectors. For the BO electronic problem, we choose the positive-energy projectors $L_{i+}$ of the one-electron Dirac Hamiltonians in the external Coulomb field of the nucleus (Furry picture). With $L_{+(N)}=\prod_{i=1}^N L_{i+}$, the BO wave function is written as
\begin{align}
  \Psi_\text{BO}(\br,\bR)
  =
  \Phi_\nopair^{[4^N]}(\br;\bR)
  \Xi^{[1]}(\bR) \;,
  \quad
  L_{+(N)} \Phi_\nopair
  =
  \Phi_\nopair
  \;.
\end{align}
with $\br=\qty(\br_1,\br_2,...,\br_N)$. 
With the nuclear rest energy subtracted from $E_\text{NP}$, our effective atomic eigenvalue equation becomes:
\begin{align}
    L_{+\qty(N)} \bar{H}^{[4^N]} L_{+\qty(N)}
    \qty[\Phi_\nopair^{[4^N]}\qty(\br;\bR)\Xi^\one\qty(\bR)]
    &=
    E_\NOPAIR
    \qty[\Phi_\nopair^{[4^N]}\qty(\br;\bR)\Xi^\one\qty(\bR)]
    \;.
\end{align}
The equations for the electronic and nuclear wave functions follow analogously to the non-relativistic case (Ref. \cite{BoOp27}). The electronic eigenvalue equation is the $N$-electron fully positive-energy projected DCB equation with the external Coulomb field of the nucleus:
\begin{align}
    L_{+\qty(N)}
    \qty[
        \sum_i
        \qty(h_i^{[4^N]}(\bp_i) - \frac{Z\alpha}{r_{i\n}})
        +
        V_\text{ee}^{[4^N]}
    ]
    L_{+\qty(N)}
    \Phi_\nopair^{[4^N]}
    &=
    E_\nopair
    \Phi_\nopair^{[4^N]}
    \label{eq:npDCB}
    \;.
\end{align}
The Hamiltonian in \eqref{eq:npDCB} commutes with the parity operator $\beta_1...\beta_N \hat{{\Pcal}}_{\text{sp}}$, where $\hat{{\Pcal}}_{\text{sp}}$ implements spatial inversion about the nucleus, $\br_{i\n} \rightarrow -\br_{i\n}$. This follows from the parity invariance of the one-electron Dirac Hamiltonians, the positive-energy projectors, and the bare electron--electron interaction. Then the no-pair eigenstates are parity eigenstates (or can be chosen to be so in the case of degeneracy) in the sense of
\begin{align}
 \beta_1...\beta_N \hat{{\Pcal}}_{\text{sp}}\ket{\Phi_{\text{np}}^{[4^N]}}=\pm\ket{\Phi_{\text{np}}^{[4^N]}} \;. \label{eq:parityeig}
\end{align}
For the atomic eigenstates (of definite parity) considered here, rigid translation of the electronic wave function gives $\ev{\bP}{\Phi_\nopair}=0$.
The equation for the nuclear wave function takes the form:
\begin{align}
    \Bigg[
        T_\n
        +
        \underbrace{\ev{\bA^{[4^N]}}{\Phi_\nopair^{[4^N]}}}_{0}
        \frac{\bP}{2M}
        +
        E_\nopair
        +
        \ev{\qty(T_\n + \bA^{[4^N]}\frac{\bP}{2M})}{\Phi_\nopair^{[4^N]}}
    \Bigg]
    \Xi^\one\qty(\bR)
    &=
    E_\NOPAIR
    \Xi^\one\qty(\bR) \label{eq:BOsep}
\end{align}
with nuclear kinetic energy $T_\n=\frac{\bP^2}{2M}$, and electron--nucleus Breit interaction:
\begin{align}
    B_\text{en}^{[4^N]}
    =
    \bA^{[4^N]}\frac{\bP}{2M}
    =
    \frac{Z\alpha}{2M}
    \sum_i
    \frac{1}{r_{i\n}}
    \qty[\balpha_i^{[4^N]} + \frac{\big(\balpha_i^{[4^N]}\br_{i\n}\big)\br_{i\n}}{r_{i\n}^2}]
    \bP
    \;.
\end{align}
The second term of Eq. (\ref{eq:BOsep}) vanishes due to Eq. (\ref{eq:parityeig}):
\begin{align}
 \ev{\bA^{[4^N]}}{\Phi_\nopair^{[4^N]}}
 &=\ev{\beta_1^2...\beta_N^2\bA^{[4^N]}}{\Phi_\nopair^{[4^N]}} \nonumber \\
 &=-\ev{\beta_1...\beta_N\bA^{[4^N]}\beta_1...\beta_N}{\Phi_\nopair^{[4^N]}} \nonumber \\
 &=-\ev{\bA^{[4^N]}}{\hat{{\Pcal}}_{\text{sp}}\Phi_\nopair^{[4^N]}} \nonumber \\
 &=-\ev{\bA^{[4^N]}}{\Phi_\nopair^{[4^N]}} \;,
\end{align}
where we used that $\acomm{\balpha_i}{\beta_i}=\bzero$, $\comm{\balpha_i}{\beta_j}=\bzero$ for $i\neq j$, and that $\bA^{[4^N]}$ is invariant under $\boldsymbol{r}_i\rightarrow2\boldsymbol{R}-\boldsymbol{r}_i$ (that is, $\br_{i\n}\rightarrow-\br_{i\n}$). 
The BO electronic energy is $E_\nopair$ with the corresponding relativistic DBOC:
\begin{align}
    \Delta E_\text{npDCB-DBOC}
    =
    \ev{\qty(T_\n + B_\text{en}^{[4^N]})}{\Phi_\nopair^{[4^N]}}
    \;.
\end{align}

For an isolated atom, both the BO electronic energy and the DBOC are independent of the nuclear position $\bR$. Eq. (\ref{eq:BOsep}) describes free translation with a constant internal energy. 
To first order in $m/M$, we obtain
\begin{equation}
 \Xi^\one\qty(\bR)=\exp(\iim\boldsymbol{K}\bR) \; , \quad 
 E_\NOPAIR=E_\nopair+\Delta E_\text{npDCB-DBOC}+\frac{\boldsymbol{K}^2}{2M} + \order{M^{-2}}   \ ,
\end{equation}
where $\boldsymbol{K}$ is the total momentum of the atom. The additive separation of the internal and translational energies is valid to the order considered here. At higher orders in $m/M$, the translational energy of the atom at a given total momentum depends on its internal state.

For comparisons to nrQED, the no-pair DCB electronic energy, with the electronic rest energies subtracted, can be expanded in the fine-structure constant $\alpha$ as
\begin{align}
    E_\nopair
    =
    E_\infty^{(2)}
    +
    E_\infty^{(4)}
    +
    E_\infty^{(5)}\qty(\DCB)
    +
    \order{m \alpha^6 \ln{(\alpha)}}
    \;.
\end{align}
$E_\infty^{(\geq5)}$ are not fully included, as those involve retardation and radiative effects (see Section II of the Supplementary for further detail). The relativistic DBOC is of order $\frac{m}{M}$, and can be expressed as:
\begin{align}
    \Delta E_\text{npDCB-DBOC}
    =
    E_M^{(2)}
    +
    E_M^{(4)}
    +
    E_M^{(5)}\qty(\DCB)
    +
    \order{m \alpha^6 \ln{(\alpha)} \frac{m}{M}}
    \;.
\end{align}
$E_M^{(2)}$ is the DBOC in the non-relativistic theory, \eqref{eq:nr_DBOC}, $E_M^{(4)}$ is the leading-order relativistic recoil correction, and $E_M^{(5)}\qty(\DCB)$ is the non-retarded, non-radiative part of $E_M^{(5)}$. Breaking down the nuclear kinetic energy and electron--nucleus Breit terms separately:
\begin{align}
    \ev{T_\n}{\Phi_\nopair}
    =
    E_M^{(2)}
    +
    E_M^{(4)}\qty(T_\n)
    +
    E_M^{(5)}\qty(\DCB)
    +
    \order{m \alpha^6 \ln{(\alpha)} \frac{m}{M}}
\end{align}
and
\begin{align}
    \ev{B_\text{en}}{\Phi_\nopair}
    =
    E_M^{(4)}\qty(B_\text{en})
    +
    \order{m \alpha^6 \frac{m}{M}}
\end{align}
with
\begin{align}
    E_M^{(4)}
    =
    E_M^{(4)}\qty(T_\n)
    +
    E_M^{(4)}\qty(B_\text{en})
    \;.
\end{align}
If the $\alpha$-dependence of these expectation values is investigated numerically, the estimated coefficients may be compared to nrQED results. 
The corresponding nrQED expressions in terms of non-relativistic (nr) expectation values are
\begin{align}
    E_M^{(2)}
    &=
    \ev{\frac{\bP^2}{2M}}_\text{nr}
    \;,
    \\
    E_M^{(4)}\qty(T_\n)
    &=
    2\Re\ev{
        H_\text{BP}
        \frac{\Pcal^\perp}{E_\infty^{(2)}-H_\text{e}}
        \frac{\bP^2}{2M}
    }_\text{nr}
    \;,
    \\
    E_M^{(4)}\qty(B_\text{en})
    &=
    \ev{W_\text{ono} + W_\text{sno}}_\text{nr}
    \;,
    \\
    E_M^{(5)}\qty(\DCB)
    &=
    \qty(\frac{19}{3}-\frac{\pi}{2})
    \frac{\alpha^2}{m^2}\sum_{i<j}
    2\Re\ev{
        \delta(\br_{ij})
        \frac{\Pcal^\perp}{E_\infty^{(2)}-H_\text{e}}
        \frac{\bP^2}{2M}
    }_\text{nr}
    \;,
    \label{eq:E^(5)_M(DCB)}
\end{align}
where $H_\text{BP}$ is the electronic Breit--Pauli Hamiltonian and $\Pcal^\perp$ projects onto the orthogonal complement of the non-relativistic reference space.
\begin{equation}
 W_\text{ono}=\frac{Z\alpha}{2mM}\sum_{i}\frac{1}{r_{i\n}}\qty(\bp_i+\frac{1}{r_{i\n}^2}\br_{i\n}(\br_{i\n}
 \bp_i))
 \bP 
\end{equation}
and 
\begin{align}
 W_\text{sno}
 &=
 \frac{gZ\alpha}{2mM}\sum_{i}\frac{1}{r^3_{\n i}}(\br_{\n i}\times\bP)
 \bS_{i}
\end{align}
are the orbit--nuclear-orbit and spin--nuclear-orbit interactions, respectively and $g=2$ at this level of the theory (note that $\boldsymbol{r}_{\n i}=-\boldsymbol{r}_{i\n}$); $\langle...\rangle_\text{nr}$ means expectation values taken with the non-relativistic wave function. Within the present npDCB model with Furry projectors, the $m\alpha^5$ part of the recoil comes purely from the finite-mass wave function correction of the high-energy electron--electron interaction (see the Supplementary Material); direct high-energy contributions of $\ev{T_\n}{\Phi_\nopair}$ or $\ev{B_\text{en}}{\Phi_\nopair}$ only come into play at higher orders. This would not be the case if free-particle projection operators were used for both the electron--electron and electron--nucleus interactions, in which case, a non-zero $m\alpha^5$ coefficient would be found even for two-electron triplet states.

In the non-relativistic theory the atomic Hamiltonian is simply $H_\text{nr}=H_\text{e}+T_\n$ with electronic Hamiltonian
\begin{align}
    H_\text{e}
    =
    \sum_i
    \qty(\frac{\bp_i^2}{2m_i} - \frac{Z\alpha}{r_{i\n}})
    +
    \sum_{i>j}
    \frac{\alpha}{r_{ij}}
    \;.
\end{align}
The DBOC to the BO electronic energy $E_\infty^{(2)}=\ev{H_\text{e}}_\text{nr}$ contains only the nuclear kinetic energy:
\begin{align}
    \Delta E_\text{nrDBOC}
    =
    \ev{T_\n}_\text{nr}
    =
    E_M^{(2)}
    \;.
    \label{eq:nr_DBOC}
\end{align}
This can also be thought of as a first-order perturbative energy correction. In fact, the non-relativistic recoil corrections can be seen as the energy corrections of Rayleigh--Schrödinger perturbation theory (RSPT) accounting for $T_\n$ as a perturbation: $E_{M^k}^{(2)}=\text{RSPT}^{(k)}\qty{T_\n}$.

\section{Numerical implementation details for the helium atom}
\noindent
All calculations were carried out using the in-house developed electronic structure program QUANTEN. The system of Hartree atomic units is used throughout the Fortran implementation, thus, all numerical results in the following sections are given in atomic units (a.u.).

We solve the two-electron fully positive-energy projected DCB equation, \eqref{eq:npDCB} with $N=2$, numerically using the wave function Ansatz \cite{JeFeMa22,FeJeMa22,FeJeMa22b,NoMaMa24}:
\begin{align}
    \ket{\Phi_\nopair}
    =
    \ket{\Phi_\nopair^\sixteen}
    =
    \hAcal
    X^\sixteen
    \sum_{\gamma=1}^{16}
    \sum_{\mu=1}^{N_\text{b}}
    c_{\gamma\mu}
    f_\mu
    \ket{e_\gamma^\sixteen}
\end{align}
with explicitly correlated Gaussian (ECG) basis functions:
\begin{align}
    f_\mu\qty(\br)
    =
    \exp\qty[-\br^\T\underline{A}_\mu\br]
    \;,
\end{align}
where the parameter matrix $\underline{A}_\mu=A_\mu^\two\otimes1^\three$ is symmetric and positive-definite. A dedicated basis set was optimized for the non-relativistic BO energy of each atomic state. The expansion coefficients were determined by solving the no-pair DCB eigenproblem variationally.
The two-particle spinor structure is given by the restricted kinetic balance:
\begin{align}
    X
    =
    X^\sixteen
    =
    X_1^\four \boxtimes X_2^\four
    =
    \diag{
        1^\four,
        \frac{\bsigma_2^\four\bp_2}{2m_2},
        \frac{\bsigma_1^\four\bp_1}{2m_1},
        \frac{(\bsigma_1^\four\bp_1)(\bsigma_2^\four\bp_2)}{4m_1m_2}
    }
    \;.
\end{align}
In implementation of expectation values and matrix elements, the kinetic balance can be understood as a transformation of the operator $\hat{O} \rightarrow X^\dagger\hat{O}X = X\hat{O}X$. Lastly, $\hAcal=\frac{1}{2}\qty(1-\hPcal)$ is the appropriate antisymmetrization operator with the $\hPcal=P_{ls,\uparrow\downarrow}^\sixteen\hat{P}_{12}$ permutation operator acting on the spinor structure as well as exchanging particle labels \cite{JeFeMa22}.

The matrix representations of operators are first built either on the complete antisymmetrized spinor basis $\qty{\hAcal X^\sixteen f_\mu \ket{e_\gamma^\sixteen}}$, or the purely singlet subspace, when possible, in order to greatly reduce computational cost. Matrices built on the complete basis can be projected into either the singlet or any of the three triplet subspaces. This reduction is used in all calculations for the 2 $^3S_1$ state of helium, choosing $M_J=M_S=0$. In this case, $\Delta E_\text{npDCB-DBOC}$ is a degenerate first-order perturbative correction to the degenerate no-pair DCB energy.

Couplings between different spin sectors are neglected in the present work. 
Their contributions to the DBOC can be evaluated using our existing $LS$-coupling scheme \cite{JeMa23}.

After choosing the spin subspace, the positive-energy (++) subspace needs to be selected. There are several different energy-projection methods \cite{JeFeMa22}. We build the $L_{+\qty(2)}=L_{++}$ projector using the numerical solutions of the Dirac equation for hydrogen-like helium:
\begin{align}
    L_{++}
    =
    L_{1+}L_{2+}
    =
    \sum_{\smqty{i\in\Omega_{1+} \\ j\in\Omega_{2+}}}
    \ketbra*{\chi_i^\pone}
    \ketbra*{\chi_j^\ptwo}
    \label{eq:L_++}
\end{align}
with $\tilde{h}_a\ket*{\chi_i^{(a)}}=\lambda_i^{(a)}\ket*{\chi_i^{(a)}}$. $\Omega_{a+}$ is the index set for the positive-energy states of particle $a$. The Dirac Hamiltonians $\tilde{h}_1$ and $\tilde{h}_2$ are built on the exact same two-particle ECG spinor basis as intended for the subsequent helium calculation, except that the permutationally symmetric subspace $\qty{\hScal X^\sixteen f_\mu \ket{e_\gamma^\sixteen}}$ is also included for an appropriate representation of one-particle states \cite{HoJeMa24}.

An approximate, but computationally cheaper approach would be solving the two-particle equation without electron--electron interaction (non-interacting helium):
\begin{align}
    L_{++}
    \approx
    \sum_{I\in\Omega_\text{thr}}
    \ketbra*{\chi_I^\ponetwo}
\end{align}
with $\qty(\tilde{h}_1+\tilde{h}_2)\ket*{\chi_I^\ponetwo}=E_I^\zero\ket*{\chi_I^\ponetwo}$, and $\Omega_\text{thr}=\qty{I \mid E_I^\zero>E_\text{thr}^\zero}$. This method is approximate, as a few Brown--Ravenhall states (elements of either the $+-$ or $-+$ subspace) may contaminate the selected $++$ subspace \cite{JeFeMa22}.

Non-relativistic wave functions were expressed on the ECG basis sets $\qty{f_\mu}$ simply as:
\begin{align}
    \ket{\Phi}
    =
    \hAcal
    \sum_{\mu=1}^{N_\text{b}}
    c_\mu
    \ket{f_\mu}
    \;.
\end{align}
The nuclear Laplacian was implemented for both the non-relativistic and no-pair DCB wave functions as:
\begin{align}
    \ev{T_\n}{\Phi}
    &=
    -
    \frac{1}{2M}
    \ev{\Delta_\bR}{\Phi}
    \nonumber\\
    &=
    -
    \frac{1}{2M}
    \bnabla_\bR
    \underbrace{\braket{\Phi}{\bnabla_\bR\Phi}}_{0}
    +
    \frac{1}{2M}
    \braket{\bnabla_\bR\Phi}
    \nonumber\\
    &=
    \frac{1}{2M}
    \sum_{i=1}^3
    \braket{\pdv{\Phi}{R_i}}
    \nonumber\\
    &=
    \frac{1}{M}
    \sum_{i=1}^3
    \frac{
        1
        -
        \Re\braket{\Phi\qty(R_i+\frac{1}{2}\delta)}{\Phi\qty(R_i-\frac{1}{2}\delta)}
    }
    {\delta^2}
    +
    \order{\delta^2}
    \;,
    \label{eq:num_2nd_deriv}
\end{align}
using a central numerical derivative:
\begin{align}
    \ket{\pdv{\Phi}{R_i}}
    =
    \frac{
        \ket{\Phi\qty(R_i+\frac{1}{2}\delta)}
        -
        \ket{\Phi\qty(R_i-\frac{1}{2}\delta)}
    }{\delta}
    +
    \order{\delta^2}
    \;.
    \label{eq:num_1st_deriv}
\end{align}
$\ket{\Phi\qty(R_i\pm\frac{1}{2}\delta)}$ is understood as simply shifting all basis functions along the $i$-th Cartesian axis by $\pm\frac{1}{2}\delta$. Since $\bR=\bzero$, the shifted ECG basis functions take the form $\tilde{f}_\mu\qty(\br)=\exp\qty[-\qty(\br\mp\frac{1}{2}\delta\be_i)^\T\underline{A}_\mu\qty(\br\mp\frac{1}{2}\delta\be_i)]$. The optimal value of $\delta$ can be found by balancing precision and numerical stability.

\subsection{Rewriting the nuclear kinetic energy}
\noindent
Regarding the implementation of $\ev{T_\n}$, the expectation value of
$\bP^2$ can be implemented `directly' as either a type of numerical derivative, or as $\ev{\qty(\bp_1 + \bp_2)^2}$, since $\bP+\bp_1+\bp_2=\bzero$ in the centre-of-mass frame. Poor basis set convergence can be observed in both cases, which is explained by the appearance of $\bp^4$-type operators during the kinetic balance transformation (see later in \eqref{eq:p_i^4}), as these operators are singular and `badly behaved' when expressed on a finite Gaussian basis. However, the identity $\bP^2=\qty(\bp_1 + \bp_2)^2$ allows for a strategy similar to Drachmanization in the non-relativistic theory \cite{Dr81,PaCeKo05,RaFeMaMa24,MaMa26}. Writing the electronic no-pair DCB Hamiltonian as:
\begin{align}
    H_\nopair
    =
    \Mcal
    +
    \Kcal
    +
    \Ucal
    +
    L_{++} V_\inst L_{++}
\end{align}
with (noting that the rest energies are subtracted off in implementation)
\begin{align}
    \Mcal
    &=
    \qty(\beta_1-1) m_1 + \qty(\beta_2-1) m_2
    \;,
    \\
    \Kcal
    &=
    \balpha_1 \bp_1 + \balpha_2 \bp_2
    \;,
    \\
    \Ucal
    &=
    - \frac{Z\alpha}{r_{1\n}} - \frac{Z\alpha}{r_{2\n}}
    \;,
\end{align}
and using the no-pair DCB eigenvalue equation, we can write:
\begin{align}
    \Kcal
    \Phi_\nopair
    &=
    \qty(
        E_\nopair
        -
        \Mcal
        -
        \Ucal
        -
        L_{++} V_\inst L_{++}
    )
    \Phi_\nopair
    \\
    \qty(\bp_1 + \bp_2)^2
    \Phi_\nopair
    &=
    \qty[
        \Kcal\qty(
            E_\nopair
            -
            \Mcal
            -
            \Ucal
            -
            L_{++} V_\inst L_{++}
        )
        +
        2 \bp_1 \bp_2
        -
        2 \qty(\balpha_1 \bp_1) \qty(\balpha_2 \bp_2)
    ]
    \Phi_\nopair
    \;.
\end{align}
This yields the identity between expectation values:
\begin{align}
    \ev{\bP^2}
&=
    \ev{\qty(\bp_1 + \bp_2)^2}
\nonumber\\
&=
    \ev{
        \qty(
            E_\nopair
            -
            \Mcal
            -
            \Ucal
            -
            L_{++} V_\inst L_{++}
        )^2
    }
    +
    2 \ev{\bp_1 \bp_2}
    -
    2 \ev{\qty(\balpha_1 \bp_1) \qty(\balpha_2 \bp_2)}
\nonumber\\
&=
    E_\nopair^2
    -
    2 E_\nopair
    \ev{
        \Mcal
        +
        \Ucal
        +
        V_\inst
    }
    +
    \ev{\Mcal^2}
    +
    \ev{\Ucal^2}
    +
    2 \ev{\Mcal \Ucal}
    \nonumber\\
    &\quad
    +
    \ev{V_\inst L_{++} V_\inst}
    +
    2\Re\ev{\qty(\Mcal + \Ucal) L_{++} V_\inst}
    +
    2 \ev{\bp_1 \bp_2}
    -
    2 \ev{\qty(\balpha_1 \bp_1) \qty(\balpha_2 \bp_2)}
    \;.
\end{align}

\noindent
We also used $L_{++}L_{++}=L_{++}$ and $L_{++}\Phi_\nopair=\Phi_\nopair$ (since we only consider positive-energy solutions). We prefer to call this rewriting of $\ev{\bP^2}$ relativistic Drachmanization, abbreviated as `relDr'. Its advantage is that the new expectation values either possess much better basis set convergence properties, or are suppressed by a factor $\alpha^2$ when switching to atomic units, making the final result much less sensitive to their accurate values. The matrix elements of operators not involving $L_{++}$ can be evaluated analytically for atomic $S$ states. However, the matrices of operator products containing $L_{++}$ can only be evaluated as products of the separate matrix representations, as $L_{++}$ is only known in a finite basis representation.

In general molecular applications (or for $L>0$ states of atoms), some of the arising ECG matrix elements cannot be evaluated analytically, but could still be efficiently computed with a single-variable numerical quadrature, as in \cite{RaFeMaMa24,MaMa26}; this is left for future work.

\subsection{\texorpdfstring{`$X\hat{O}X$' balance transformed operators}{`XOX' balance transformed operators}}
\noindent
The square of the restricted kinetic balance is:
\begin{align}
    X^2
    =
    \diag{
        1^\four,
        \frac{\bp_2^2}{4m_2^2}1^\four,
        \frac{\bp_1^2}{4m_1^2}1^\four,
        \frac{\bp_1^2\bp_2^2}{16m_1^2m_2^2}1^\four
    }
    \;.
\end{align}
Operators originally appearing in the relativistic DBOC:
\begin{align}
    X T_\n X
    &=
    \frac{1}{2M}
    X^2
    \bP^2
\end{align}
and
\begin{align}
    &X B_\text{en} X
    \\
    &=
    \frac{1}{2M}
    X
    \bA^\sixteen
    X
    \bP
    \\
    &=
    \frac{1}{2M}
    X
    \mqty(
        0^\four & \bb_2^\four & \bb_1^\four & 0^\four \\
        \bb_2^\four & 0^\four & 0^\four & \bb_1^\four \\
        \bb_1^\four & 0^\four & 0^\four & \bb_2^\four \\
        0^\four & \bb_1^\four & \bb_2^\four & 0^\four
    )
    X
    \bP
    \\
    &=
    \frac{1}{2M}
    \mqty(
        0^\four & \bb_2^\four\frac{(\bsigma_2^\four\bp_2)}{2m_2} & \bb_1^\four\frac{(\bsigma_1^\four\bp_1)}{2m_1} & 0^\four \\
        \frac{(\bsigma_2^\four\bp_2)}{2m_2}\bb_2^\four & 0^\four & 0^\four & \frac{(\bsigma_2^\four\bp_2)}{2m_2}\bb_1^\four\frac{(\bsigma_1^\four\bp_1)(\bsigma_2^\four\bp_2)}{4m_1m_2} \\
        \frac{(\bsigma_1^\four\bp_1)}{2m_1}\bb_1^\four & 0^\four & 0^\four & \frac{(\bsigma_1^\four\bp_1)}{2m_1}\bb_2^\four\frac{(\bsigma_1^\four\bp_1)(\bsigma_2^\four\bp_2)}{4m_1m_2} \\
        0^\four & \frac{(\bsigma_1^\four\bp_1)(\bsigma_2^\four\bp_2)}{4m_1m_2}\bb_1^\four\frac{(\bsigma_2^\four\bp_2)}{2m_2} & \frac{(\bsigma_1^\four\bp_1)(\bsigma_2^\four\bp_2)}{4m_1m_2}\bb_2^\four\frac{(\bsigma_1^\four\bp_1)}{2m_1} & 0^\four
    )
    \bP
\end{align}
with
\begin{align}
    \bb_i^\four
    =
    \frac{Z\alpha}{r_{i\n}}
    \qty[\bsigma_i^\four + \frac{\big(\bsigma_i^\four\br_{i\n}\big)\br_{i\n}}{r_{i\n}^2}]
    \;.
\end{align}
Operators appearing in the replacement $\bP^2=\qty(\bp_1 + \bp_2)^2$:
\begin{align}
    X \bp_i^2 X
    &=
    X^2 \bp_i^2
    \;,
    \label{eq:p_i^4}
    \\
    X \bp_1\bp_2 X
    &=
    X^2 \bp_1\bp_2
    \;.
\end{align}
New operators appearing in the relDr rewriting of $T_\n$:
\begin{align}
    \Mcal
    &=
    \diag{
        0^\four,
        -2m_21^\four,
        -2m_11^\four,
        -2\qty(m_1+m_2)1^\four
    }
    \;,
    \\
    \Mcal^2
    &=
    \diag{
        0^\four,
        4m_2^21^\four,
        4m_1^21^\four,
        4\qty(m_1+m_2)^21^\four
    }
    \;,
    \\
    X \Mcal^2 X
    &=
    \diag{
        0^\four,
        \bp_2^21^\four,
        \bp_1^21^\four,
        \frac{\bp_1^2\bp_2^2}{4\mu^2}1^\four
    }
    \;,
    \\
    X \Ucal^2 X
    &=
    \diag{
        \Ucal^21^\four,
        \frac{(\bsigma_2^\four\bp_2)\Ucal^2(\bsigma_2^\four\bp_2)}{4m_2^2},
        \frac{(\bsigma_1^\four\bp_1)\Ucal^2(\bsigma_1^\four\bp_1)}{4m_1^2},
        \frac{(\bsigma_1^\four\bp_1)(\bsigma_2^\four\bp_2)\Ucal^2(\bsigma_1^\four\bp_1)(\bsigma_2^\four\bp_2)}{16m_1^2m_2^2}
    }
    \;,
    \\
    X \Mcal\Ucal X
    &=
    -
    \diag{
        0^\four,
        \frac{(\bsigma_2^\four\bp_2)\Ucal(\bsigma_2^\four\bp_2)}{2m_2},
        \frac{(\bsigma_1^\four\bp_1)\Ucal(\bsigma_1^\four\bp_1)}{2m_1},
        \frac{(\bsigma_1^\four\bp_1)(\bsigma_2^\four\bp_2)\Ucal(\bsigma_1^\four\bp_1)(\bsigma_2^\four\bp_2)}{8m_1m_2\mu}
    }
    \;,
\end{align}
with
\begin{align}
    \mu
    =
    \frac{m_1m_2}{m_1+m_2}
    \;,
\end{align}
and
\begin{align}
    \qty(\balpha_1 \bp_1) \qty(\balpha_2 \bp_2)
    &=
    \mqty(
        0^\four & 0^\four & 0^\four & (\bsigma_1^\four\bp_1)(\bsigma_2^\four\bp_2) \\
        0^\four & 0^\four & (\bsigma_1^\four\bp_1)(\bsigma_2^\four\bp_2) & 0^\four \\
        0^\four & (\bsigma_1^\four\bp_1)(\bsigma_2^\four\bp_2) & 0^\four & 0^\four \\
        (\bsigma_1^\four\bp_1)(\bsigma_2^\four\bp_2) & 0^\four & 0^\four & 0^\four
    )
    \;,
    \\
    X \qty(\balpha_1 \bp_1) \qty(\balpha_2 \bp_2) X
    &=
    \mqty(
        0^\four & 0^\four & 0^\four & 1^\four \\
        0^\four & 0^\four & 1^\four & 0^\four \\
        0^\four & 1^\four & 0^\four & 0^\four \\
        1^\four & 0^\four & 0^\four & 0^\four
    )
    \frac{\bp_1^2\bp_2^2}{4m_1m_2}
    \;.
\end{align}

\section{Relativistic recoil in the non-interacting limit \label{sec:nonint}}
\noindent
Reproducing the analytical results for hydrogen-like ions (hence, for non-interacting helium-like systems) is an important check on the implementation and on the numerical accuracy of our computations. The necessity of rewriting the expectation value of $\bP^2$ according to the previous section was ascertained during this analysis. The $\bP^2$ and the Breit terms can be analytically evaluated for hydrogen-like ions with the help of relativistic virial relations \cite{Sh85,Sh98,Sh03}. Quoting only results for $\kappa=-1$ states, we will need the following one-electron expectation values:
\begin{align}
 \langle\beta m\rangle&=E_{n}=m\frac{\gamma+n-1  }{N} \;, \\
\left\langle U\right\rangle&=-\langle\boldsymbol{\alpha}
\bp\rangle=-m\frac{(Z\alpha)^2(1+(n-1)\gamma)}{\gamma N^3} \;, \\
 \left\langle\bp^2\right\rangle
 &=
 m^2-E_n^2+2m^2\frac{(Z\alpha)^4[2(\gamma+n-1)+N+(n-1)(2\gamma+1)(2\gamma-1)]}{N^4\gamma(2\gamma+1)(2\gamma-1)} \;, \label{eq:p2} \\
 \left\langle U^2\right\rangle&=2m^2\frac{(Z\alpha)^4(2(\gamma+n-1)+N)}{N^4\gamma(2\gamma+1)(2\gamma-1)} \;, \\
 \left\langle \beta U\right\rangle&=-\frac{m^2-E_{n}^2}{m} \;, \\
 \langle B_\text{en} \rangle
 &=
 -m\frac{(Z\alpha)^4[2(\gamma+n-1)+N+(n-1)(2\gamma+1)(2\gamma-1)]}{N^4\gamma(2\gamma+1)(2\gamma-1)}\frac{m}{M} \;, \label{eq:breit}\\
 \left\langle\frac{\bp^2}{2M}+B_\text{en}\right\rangle&=\frac{m^2-E_{n}^2}{2M} \;,
\end{align}
where $U=-\frac{Z\alpha}{r}$, $\gamma=\sqrt{1-(Z\alpha)^2}$ and $N=\sqrt{(\gamma+n-1)^2+(Z\alpha)^2}$; expectation values for non-interacting helium $S$ states can be assembled from these.

As a test, we computed all relevant expectation values for the non-interacting 1 $^1S_0$ and 2 $^1S_0$ states of helium using basis sets of 400 ECGs optimized for the respective non-relativistic, non-interacting energies.
The results are displayed in \tabref{tab:nonint}: the advantage of the relDr representation of $\langle\bP^2\rangle$ over direct evaluation is evident.
\begin{table}[h]
    \centering
    \caption{Comparison of numerical and analytic results for the relativistic recoil correction of the non-interacting helium atom in the 1 $^1S_0$ and 2 $^1S_0$ states ($\Eh$). Each `numerical' row is split in two in columns $\langle\frac{\bP^2}{2M}\rangle/(\frac{m}{M})$ and $[\langle\frac{\bP^2}{2M}\rangle+\langle B_\text{en} \rangle]/(\frac{m}{M})$, upper ($^a$) and lower ($^b$) numbers corresponding to direct and relDr evaluation, respectively.}
    \label{tab:nonint}
    \begin{tabular}{l|l|ccccc}
    \hline\hline
    & & $E_\text{nonrel}$ & $E_\text{rel}$ & $\langle\frac{\bP^2}{2M}\rangle/(\frac{m}{M})$ & $\langle B_\text{en} \rangle/(\alpha^2\frac{m}{M})$ & $[\langle\frac{\bP^2}{2M}\rangle+\langle B_\text{en} \rangle]/(\frac{m}{M})$ \\
    \hline
        \multirow{2}{*}{1 $^1S_0$} & numerical & --3.999 999 999 992 & --4.000 213 028 08 & \begin{tabular}{l} 4.001 704 4024$^a$ \\ 4.001 704 5877$^b$ \end{tabular} & --32.010 224 0531 & \begin{tabular}{l} 3.999 999 8146$^a$ \\ 3.999 999 9999$^b$ \end{tabular} \\
        & analytical & --4.000 000 000 000 & --4.000 213 028 11 & 4.001 704 5880\;\: & --32.010 227 3462 & 4.000 000 0000\;\: \\
    \hline
        \multirow{2}{*}{2 $^1S_0$} & numerical & --2.499 999 999 973 & --2.500 139 799 83 & \begin{tabular}{l} 2.501 038 5992$^a$ \\ 2.501 038 7350$^b$ \end{tabular} & --19.006 229 6023 & \begin{tabular}{l} 2.500 026 4917$^a$ \\ 2.500 026 6276$^b$ \end{tabular} \\
        & analytical & --2.500 000 000 000 & --2.500 139 799 87 & 2.501 038 7361\;\: & --19.006 232 3125 & 2.500 026 6285\;\: \\
    \hline\hline
    \end{tabular}
\end{table}

\clearpage
\section{\texorpdfstring{Numerical results for $S$ states of the helium atom}{Numerical results for S states of the helium atom}}
\noindent
Our main numerical results for the three lowest \(S\) states of helium, \(1\,^1S_0\) (ground), \(2\,^1S_0\), and \(2\,^3S_1\), are collected in Table~\ref{tab:DBOC_final_total}. The relativistic treatment decreases the DBOC for both singlet states and increases it for the triplet state. The largest relativistic effect is observed for the ground state. The numerical convergence of the individual contributions to the DBOC and their dependence on the fine-structure constant are discussed in the following subsections.

\begin{table}[h]
    \centering
    \caption{%
    Final non-relativistic (nr) and correlated no-pair Dirac-Coulomb-Breit (npDCB) results for the diagonal Born-Oppenheimer correction (DBOC) to the energies of the three lowest $S$ states of helium, in units of $\frac{m}{M}\Eh$.
    }
    \label{tab:DBOC_final_total}
    \begin{tabular}{l|c|c}
        \hline\hline
        \multicolumn{1}{c}{State} & 
        \multicolumn{1}{|c}{nrDBOC} &
        \multicolumn{1}{|c}{npDCB-DBOC} \\
        &
        \multicolumn{1}{|c}{$\ev{T_\n}_\text{nr}$$^a$} &
        \multicolumn{1}{|c}{$\ev{\qty(T_\n + B_\text{en})}{\Phi_\nopair}$$^b$} \\
        \hline
        1 $^1S_0$ & 3.062 793 852 123\wsp\wsp    & 3.062 678 241 4\wsp \\
        2 $^1S_0$ & 2.155 477 910 31\wsp\wsp\wsp & 2.155 474 156 7\wsp \\
        2 $^3S_1$ & 2.182 671 508 943 1          & 2.182 676 258 75 \\
        \hline\hline
    \end{tabular}
    \begin{flushleft}
    {\footnotesize
        $^a$ Basis set convergence can be seen in Tables S7, S8, and S9 in the Supplementary Material.\\
        $^b$ The numerical precision is limited by that of $\ev{T_\n}{\Phi_\nopair}$. The basis set convergence is shown in \tabref{tab:np_T_n_relDr}.
    }
    \end{flushleft}
\end{table}

\subsection{\texorpdfstring{$\ev{T_\n}$ with direct implementation of $\ev{\bP^2}$}{< T\_n > with direct implementation of < P\^2 >}}
\noindent
$\ev{\bP^2}$ was implemented using central numerical derivatives according to \eqref{eq:num_2nd_deriv}. The analytic direct implementation as $\ev{\qty(\bp_1+\bp_2)^2}$, involving only analytic ECG integrals, confirmed the numerical precision of the numerical-derivative approach. Poor basis set convergence was observed in both cases, signalling the need for the relDr implementation.
\begin{table}[h]
    \centering
    \caption{Results for the npDCB-$T_\n$ correction in the direct implementation ($\frac{m}{M}\Eh$) for He 1 $^1S_0$.}
    \begin{tabular}{l|l|l|l|l|l|l}
        \hline\hline
        &
        \multicolumn{6}{c}{$-\lg{\qty(\delta/\text{bohr})}$} \\
        \hline
        \multicolumn{1}{c|}{$N_\text{b}$} &
        \multicolumn{1}{c|}{4} &
        \multicolumn{1}{c|}{5} &
        \multicolumn{1}{c|}{6} &
        \multicolumn{1}{c|}{7*} &
        \multicolumn{1}{c|}{8} &
        \multicolumn{1}{c}{9} \\
        \hline
        100  & 3.063 883 684 31 & 3.063 883 725 96 & 3.063 883 726 38 & 3.063 883 726 38 & 3.063 883 726 38 & 3.063 883 726 38 \\
        200  & 3.063 884 401 20 & 3.063 884 478 48 & 3.063 884 479 28 & 3.063 884 479 29 & 3.063 884 479 29 & 3.063 884 479 27 \\
        300  & 3.063 884 422 27 & 3.063 884 498 59 & 3.063 884 499 39 & 3.063 884 499 39 & 3.063 884 499 39 & 3.063 884 499 44 \\
        400  & 3.063 884 424 47 & 3.063 884 500 44 & 3.063 884 501 23 & 3.063 884 501 23 & 3.063 884 501 23 & 3.063 884 501 31 \\
        500  & 3.063 884 430 05 & 3.063 884 509 30 & 3.063 884 510 13 & 3.063 884 510 14 & 3.063 884 510 14 & 3.063 884 509 68 \\
        600  & 3.063 884 428 58 & 3.063 884 507 20 & 3.063 884 508 02 & 3.063 884 508 03 & 3.063 884 508 03 & 3.063 884 507 95 \\
        700  & 3.063 884 445 10 & 3.063 884 536 00 & 3.063 884 536 99 & 3.063 884 537 00 & 3.063 884 537 00 & 3.063 884 537 54 \\
        800  & 3.063 884 445 24 & 3.063 884 535 99 & 3.063 884 536 97 & 3.063 884 536 98 & 3.063 884 536 98 & 3.063 884 536 89 \\
        900  & 3.063 884 445 32 & 3.063 884 536 52 & 3.063 884 537 51 & 3.063 884 537 52 & 3.063 884 537 56 & 3.063 884 541 51 \\
        1000 & 3.063 884 444 80 & 3.063 884 535 93 & 3.063 884 536 92 & 3.063 884 536 94 & 3.063 884 537 17 & 3.063 884 560 83 \\
        \hline\hline
    \end{tabular}
    \begin{flushleft}
    {\footnotesize
        * The optimal choice is $\delta=10^{-7}\:\text{bohr}$, this column matches the results of the analytic implementation with $\ev{\qty(\bp_1+\bp_2)^2}$.
    }
    \end{flushleft}
\end{table}
\begin{table}[h]
    \centering
    \caption{Results for the npDCB-$T_\n$ correction in the direct implementation ($\frac{m}{M}\Eh$) for He 2 $^1S_0$.}
    \begin{tabular}{l|l|l|l|l|l|l}
        \hline\hline
        &
        \multicolumn{6}{c}{$-\lg{\qty(\delta/\text{bohr})}$} \\
        \hline
        \multicolumn{1}{c|}{$N_\text{b}$} &
        \multicolumn{1}{c|}{4} &
        \multicolumn{1}{c|}{5} &
        \multicolumn{1}{c|}{6} &
        \multicolumn{1}{c|}{7*} &
        \multicolumn{1}{c|}{8} &
        \multicolumn{1}{c}{9} \\
        \hline
        100  & 2.156 359 872 41 & 2.156 359 896 52 & 2.156 359 896 76 & 2.156 359 896 76 & 2.156 359 896 76 & 2.156 359 896 76 \\
        200  & 2.156 361 203 52 & 2.156 361 243 54 & 2.156 361 243 95 & 2.156 361 243 95 & 2.156 361 243 95 & 2.156 361 243 95 \\
        300  & 2.156 361 300 57 & 2.156 361 356 57 & 2.156 361 357 16 & 2.156 361 357 17 & 2.156 361 357 17 & 2.156 361 357 17 \\
        400  & 2.156 361 309 74 & 2.156 361 365 55 & 2.156 361 366 14 & 2.156 361 366 15 & 2.156 361 366 15 & 2.156 361 366 14 \\
        500  & 2.156 361 312 55 & 2.156 361 370 64 & 2.156 361 371 26 & 2.156 361 371 27 & 2.156 361 371 27 & 2.156 361 371 25 \\
        600  & 2.156 361 315 83 & 2.156 361 374 34 & 2.156 361 374 96 & 2.156 361 374 97 & 2.156 361 374 97 & 2.156 361 374 97 \\
        700  & 2.156 361 318 56 & 2.156 361 380 45 & 2.156 361 381 12 & 2.156 361 381 12 & 2.156 361 381 12 & 2.156 361 381 12 \\
        800  & 2.156 361 318 28 & 2.156 361 379 07 & 2.156 361 379 72 & 2.156 361 379 73 & 2.156 361 379 73 & 2.156 361 379 75 \\
        900  & 2.156 361 318 54 & 2.156 361 379 59 & 2.156 361 380 25 & 2.156 361 380 26 & 2.156 361 380 25 & 2.156 361 380 13 \\
        1000 & 2.156 361 319 00 & 2.156 361 381 38 & 2.156 361 382 05 & 2.156 361 382 06 & 2.156 361 382 05 & 2.156 361 381 96 \\
        \hline\hline
    \end{tabular}
    \begin{flushleft}
    {\footnotesize
        * The optimal choice is $\delta=10^{-7}\:\text{bohr}$, this column matches the results of the analytic implementation with $\ev{\qty(\bp_1+\bp_2)^2}$.
    }
    \end{flushleft}
\end{table}
\begin{table}[h]
    \centering
    \caption{Results for the npDCB-$T_\n$ correction in the direct implementation ($\frac{m}{M}\Eh$) for He 2 $^3S_1$.}
    \begin{tabular}{l|l|l|l|l|l|l}
        \hline\hline
        &
        \multicolumn{6}{c}{$-\lg{\qty(\delta/\text{bohr})}$} \\
        \hline
        \multicolumn{1}{c|}{$N_\text{b}$} &
        \multicolumn{1}{c|}{4} &
        \multicolumn{1}{c|}{5} &
        \multicolumn{1}{c|}{6} &
        \multicolumn{1}{c|}{7*} &
        \multicolumn{1}{c|}{8} &
        \multicolumn{1}{c}{9} \\
        \hline
        100 & 2.183 576 455 30 & 2.183 576 487 18 & 2.183 576 487 50 & 2.183 576 487 50 & 2.183 576 487 50 & 2.183 576 487 50 \\
        200 & 2.183 576 639 76 & 2.183 576 688 91 & 2.183 576 689 41 & 2.183 576 689 42 & 2.183 576 689 42 & 2.183 576 689 42 \\
        300 & 2.183 576 655 58 & 2.183 576 713 29 & 2.183 576 713 90 & 2.183 576 713 91 & 2.183 576 713 91 & 2.183 576 713 91 \\
        400 & 2.183 576 657 72 & 2.183 576 715 44 & 2.183 576 716 05 & 2.183 576 716 06 & 2.183 576 716 06 & 2.183 576 716 06 \\
        500 & 2.183 576 666 24 & 2.183 576 738 48 & 2.183 576 739 33 & 2.183 576 739 33 & 2.183 576 739 33 & 2.183 576 739 33 \\
        600 & 2.183 576 666 51 & 2.183 576 738 90 & 2.183 576 739 76 & 2.183 576 739 77 & 2.183 576 739 77 & 2.183 576 739 77 \\
        700 & 2.183 576 666 54 & 2.183 576 738 65 & 2.183 576 739 50 & 2.183 576 739 51 & 2.183 576 739 51 & 2.183 576 739 51 \\
        800 & 2.183 576 666 56 & 2.183 576 738 71 & 2.183 576 739 56 & 2.183 576 739 57 & 2.183 576 739 57 & 2.183 576 739 57 \\
        \hline\hline
    \end{tabular}
    \begin{flushleft}
    {\footnotesize
        * The optimal choice is $\delta=10^{-7}\:\text{bohr}$, this column matches the results of the analytic implementation with $\ev{\qty(\bp_1+\bp_2)^2}$.
    }
    \end{flushleft}
\end{table}

\clearpage
\subsection{\texorpdfstring{$\ev{T_\n}$ with relDr implementation of $\ev{\bP^2}$}{< T\_n > with relDr implementation of < P\^2 >}}
\noindent
In the relDr implementation $\ev{T_\n}$ is assembled from nine separately evaluated expectation values. Two of these involve $L_{++}$, which is represented on the same finite basis as the no-pair DCB wave function. This incomplete representation of $L_{++}$ is believed to cause the slower convergence observed in the case of these two expectation values compared to the other seven. Improvement was observed upon the extension of the large basis sets with smaller auxiliary basis sets, which were specifically optimized targeting the quantity $\ev{V_\inst L_{++} V_\inst}$, following \eqref{eq:aux_opt}.
\begin{table}[h]
    \centering
    \caption{Convergence of the npDCB-$T_\n$ correction in the relDr implementation ($\frac{m}{M}\Eh$).}
    \label{tab:np_T_n_relDr}
    \begin{tabular}{l|l|l|l}
        \hline\hline
        \multicolumn{1}{c|}{$N_\text{b}$} &
        \multicolumn{1}{c|}{He 1 $^1S_0$} &
        \multicolumn{1}{c|}{He 2 $^1S_0$} &
        \multicolumn{1}{c}{He 2 $^3S_1$} \\
        \hline
        100  & 3.063 884 374 074 & 2.156 360 896 332 & 2.183 576 723 540 52 \\
        200  & 3.063 884 576 581 & 2.156 361 380 643 & 2.183 576 773 312 23 \\
        300  & 3.063 884 603 133 & 2.156 361 421 909 & 2.183 576 776 404 99 \\
        400  & 3.063 884 606 378 & 2.156 361 431 732 & 2.183 576 777 740 07 \\
        500  & 3.063 884 607 922 & 2.156 361 433 119 & 2.183 576 778 319 64 \\
        600  & 3.063 884 608 416 & 2.156 361 435 170 & 2.183 576 778 523 36 \\
        700  & 3.063 884 608 510 & 2.156 361 435 584 & 2.183 576 778 533 91 \\
        800  & 3.063 884 608 776 & 2.156 361 435 906 & 2.183 576 778 546 60 \\
        900  & 3.063 884 608 719 & 2.156 361 436 013 &  \\
        1000 & 3.063 884 608 790 & 2.156 361 436 076 &  \\
        \hline\hline
    \end{tabular}
\end{table}
\begin{table}[h]
    \centering
    \caption{Convergence of the expectation values appearing in relDr for He 1 $^1S_0$, all entries given in terms of atomic energy and momentum units $\Eh=m\alpha^2$ and $p_0=m\alpha$.}
    \begin{tabular}{l|c|c|c|c|c}
        \hline\hline
        \multicolumn{1}{c|}{$N_\text{b}$} &
        \multicolumn{1}{c|}{$\ev{\Mcal+\Ucal} \ / \ \Eh$} &
        \multicolumn{1}{c|}{$\ev{V_\inst} \ / \ \Eh$} &
        \multicolumn{1}{c|}{$\ev{\Mcal^2} \ / \ \Eh^2$} &
        \multicolumn{1}{c|}{$\ev{\Ucal^2} \ / \ \Eh^2$} &
        \multicolumn{1}{c}{$\ev{\Mcal\Ucal} \ / \ \Eh^2$} \\
        \hline
        100  & --9.657 534 844 705 & 0.945 864 580 458 & 109 063.956 056 83 & 69.822 870 436 & 19.766 484 431 2 \\
        200  & --9.657 534 860 978 & 0.945 864 473 795 & 109 063.956 836 06 & 69.822 933 314 & 19.766 505 915 7 \\
        300  & --9.657 534 875 962 & 0.945 864 468 008 & 109 063.957 108 74 & 69.822 933 942 & 19.766 506 519 3 \\
        400  & --9.657 534 876 628 & 0.945 864 467 515 & 109 063.957 121 53 & 69.822 933 967 & 19.766 506 563 4 \\
        500  & --9.657 534 876 868 & 0.945 864 467 330 & 109 063.957 126 30 & 69.822 934 316 & 19.766 506 620 1 \\
        600  & --9.657 534 876 726 & 0.945 864 467 286 & 109 063.957 124 18 & 69.822 934 222 & 19.766 506 606 8 \\
        700  & --9.657 534 876 750 & 0.945 864 467 270 & 109 063.957 124 54 & 69.822 935 313 & 19.766 506 724 9 \\
        800  & --9.657 534 876 683 & 0.945 864 467 248 & 109 063.957 123 67 & 69.822 935 301 & 19.766 506 725 3 \\
        900  & --9.657 534 876 680 & 0.945 864 467 247 & 109 063.957 123 60 & 69.822 935 337 & 19.766 506 730 5 \\
        1000 & --9.657 534 876 650 & 0.945 864 467 235 & 109 063.957 123 24 & 69.822 935 352 & 19.766 506 735 6 \\
        \hline\hline
        \multicolumn{1}{c|}{} &
        \multicolumn{1}{c|}{$\ev{V_\inst L_{++} V_\inst} \ / \ \Eh^2$} &
        \multicolumn{1}{c|}{$2\Re\ev{\qty(\Mcal+\Ucal) L_{++} V_\inst} \ / \ \Eh^2$} &
        \multicolumn{1}{c|}{$\ev{\bp_1\bp_2} \ / \ p_0^2$} &
        \multicolumn{1}{c|}{$\ev{\qty(\balpha_1\bp_1)\qty(\balpha_2\bp_2)} \ / \ p_0^2$} \\
        \hline
        100  & 1.466 628 27 & --22.322 237 078 & 0.159 128 661 988 & 0.000 379 760 968 \\
        200  & 1.469 615 92 & --22.320 864 740 & 0.159 128 773 080 & 0.000 379 809 168 \\
        300  & 1.470 678 63 & --22.320 682 741 & 0.159 128 773 813 & 0.000 379 823 795 \\
        400  & 1.470 873 37 & --22.320 666 882 & 0.159 128 773 619 & 0.000 379 826 306 \\
        500  & 1.470 959 38 & --22.320 661 107 & 0.159 128 773 645 & 0.000 379 827 371 \\
        600  & 1.470 962 42 & --22.320 660 428 & 0.159 128 774 119 & 0.000 379 827 391 \\
        700  & 1.470 963 78 & --22.320 660 070 & 0.159 128 774 141 & 0.000 379 827 409 \\
        800  & 1.470 964 08 & --22.320 660 031 & 0.159 128 774 425 & 0.000 379 827 414 \\
        900  & 1.470 964 22 & --22.320 659 979 & 0.159 128 774 365 & 0.000 379 827 415 \\
        1000 & 1.470 964 35 & --22.320 659 931 & 0.159 128 774 442 & 0.000 379 827 417 \\
        \hline\hline
    \end{tabular}
\end{table}
\begin{table}[h]
    \centering
    \caption{Convergence of the expectation values appearing in relDr for He 2 $^1S_0$, all entries given in terms of atomic energy and momentum units $\Eh=m\alpha^2$ and $p_0=m\alpha$.}
    \begin{tabular}{l|c|c|c|c|c}
        \hline\hline
        \multicolumn{1}{c|}{$N_\text{b}$} &
        \multicolumn{1}{c|}{$\ev{\Mcal+\Ucal} \ / \ \Eh$} &
        \multicolumn{1}{c|}{$\ev{V_\inst} \ / \ \Eh$} &
        \multicolumn{1}{c|}{$\ev{\Mcal^2} \ / \ \Eh^2$} &
        \multicolumn{1}{c|}{$\ev{\Ucal^2} \ / \ \Eh^2$} &
        \multicolumn{1}{c}{$\ev{\Mcal\Ucal} \ / \ \Eh^2$} \\
        \hline
        100  & --6.688 151 608 894 & 0.249 689 999 553 & 80 602.621 428 68 & 37.681 220 580 & 10.107 849 865 6 \\
        200  & --6.688 151 684 859 & 0.249 689 929 032 & 80 602.622 561 03 & 37.681 372 184 & 10.107 897 451 4 \\
        300  & --6.688 151 711 571 & 0.249 689 926 657 & 80 602.622 905 41 & 37.681 376 988 & 10.107 898 967 6 \\
        400  & --6.688 151 711 588 & 0.249 689 926 607 & 80 602.622 895 21 & 37.681 377 055 & 10.107 899 013 2 \\
        500  & --6.688 151 711 303 & 0.249 689 926 497 & 80 602.622 890 39 & 37.681 377 035 & 10.107 899 014 6 \\
        600  & --6.688 151 711 275 & 0.249 689 926 502 & 80 602.622 889 26 & 37.681 377 176 & 10.107 899 041 2 \\
        700  & --6.688 151 711 510 & 0.249 689 926 576 & 80 602.622 891 93 & 37.681 377 244 & 10.107 899 042 2 \\
        800  & --6.688 151 711 432 & 0.249 689 926 558 & 80 602.622 890 75 & 37.681 377 230 & 10.107 899 043 5 \\
        900  & --6.688 151 711 556 & 0.249 689 926 587 & 80 602.622 892 45 & 37.681 377 227 & 10.107 899 042 9 \\
        1000 & --6.688 151 711 623 & 0.249 689 926 608 & 80 602.622 893 21 & 37.681 377 198 & 10.107 899 032 8 \\
        \hline\hline
        \multicolumn{1}{c|}{} &
        \multicolumn{1}{c|}{$\ev{V_\inst L_{++} V_\inst} \ / \ \Eh^2$} &
        \multicolumn{1}{c|}{$2\Re\ev{\qty(\Mcal+\Ucal) L_{++} V_\inst} \ / \ \Eh^2$} &
        \multicolumn{1}{c|}{$\ev{\bp_1\bp_2} \ / \ p_0^2$} &
        \multicolumn{1}{c|}{$\ev{\qty(\balpha_1\bp_1)\qty(\balpha_2\bp_2)} \ / \ p_0^2$} \\
        \hline
        100  & 0.143 543 02 & --4.092 446 513 & 0.009 514 322 550 & 0.000 076 040 431 \\
        200  & 0.143 793 80 & --4.092 158 962 & 0.009 514 761 685 & 0.000 076 046 274 \\
        300  & 0.144 122 21 & --4.091 967 105 & 0.009 514 785 351 & 0.000 076 051 899 \\
        400  & 0.144 204 83 & --4.091 954 284 & 0.009 514 794 037 & 0.000 076 053 036 \\
        500  & 0.144 213 97 & --4.091 952 437 & 0.009 514 795 379 & 0.000 076 053 154 \\
        600  & 0.144 214 27 & --4.091 952 169 & 0.009 514 797 443 & 0.000 076 053 158 \\
        700  & 0.144 214 73 & --4.091 951 878 & 0.009 514 797 771 & 0.000 076 053 165 \\
        800  & 0.144 214 82 & --4.091 951 821 & 0.009 514 798 123 & 0.000 076 053 166 \\
        900  & 0.144 214 94 & --4.091 951 740 & 0.009 514 798 181 & 0.000 076 053 168 \\
        1000 & 0.144 215 13 & --4.091 951 634 & 0.009 514 798 219 & 0.000 076 053 170 \\
        \hline\hline
    \end{tabular}
\end{table}
\begin{table}[h]
    \centering
    \caption{Convergence of the expectation values appearing in relDr for He 2 $^3S_1$, all entries given in terms of atomic energy and momentum units $\Eh=m\alpha^2$ and $p_0=m\alpha$.}
    \begin{tabular}{l|c|c|c|c|c}
        \hline\hline
        \multicolumn{1}{c|}{$N_\text{b}$} &
        \multicolumn{1}{c|}{$\ev{\Mcal+\Ucal} \ / \ \Eh$} &
        \multicolumn{1}{c|}{$\ev{V_\inst} \ / \ \Eh$} &
        \multicolumn{1}{c|}{$\ev{\Mcal^2} \ / \ \Eh^2$} &
        \multicolumn{1}{c|}{$\ev{\Ucal^2} \ / \ \Eh^2$} &
        \multicolumn{1}{c}{$\ev{\Mcal\Ucal} \ / \ \Eh^2$} \\
        \hline
        100 & --6.794 479 388 028 & 0.268 214 712 811 89 & 81 701.257 658 663 & 37.860 901 116 79 & 9.921 442 354 0 \\
        200 & --6.794 479 411 629 & 0.268 214 711 308 62 & 81 701.258 042 783 & 37.860 912 909 15 & 9.921 445 104 9 \\
        300 & --6.794 479 411 777 & 0.268 214 711 204 95 & 81 701.258 044 832 & 37.860 914 174 93 & 9.921 445 288 8 \\
        400 & --6.794 479 412 131 & 0.268 214 711 198 56 & 81 701.258 051 028 & 37.860 914 226 48 & 9.921 445 301 3 \\
        500 & --6.794 479 412 418 & 0.268 214 711 228 40 & 81 701.258 055 252 & 37.860 915 054 72 & 9.921 445 379 7 \\
        600 & --6.794 479 412 515 & 0.268 214 711 238 44 & 81 701.258 056 847 & 37.860 915 060 58 & 9.921 445 381 2 \\
        700 & --6.794 479 412 526 & 0.268 214 711 240 42 & 81 701.258 056 944 & 37.860 915 057 53 & 9.921 445 381 5 \\
        800 & --6.794 479 412 532 & 0.268 214 711 241 11 & 81 701.258 057 029 & 37.860 915 058 74 & 9.921 445 381 5 \\
        \hline\hline
        \multicolumn{1}{c|}{} &
        \multicolumn{1}{c|}{$\ev{V_\inst L_{++} V_\inst} \ / \ \Eh^2$} &
        \multicolumn{1}{c|}{$2\Re\ev{\qty(\Mcal+\Ucal) L_{++} V_\inst} \ / \ \Eh^2$} &
        \multicolumn{1}{c|}{$\ev{\bp_1\bp_2} \ / \ p_0^2$} &
        \multicolumn{1}{c|}{$\ev{\qty(\balpha_1\bp_1)\qty(\balpha_2\bp_2)} \ / \ p_0^2$} \\
        \hline
        100 & 0.088 913 377 82 & --3.819 134 273 42 & 0.007 444 334 635 & 0.000 026 002 229 65 \\
        200 & 0.088 917 806 87 & --3.819 124 522 69 & 0.007 444 373 358 & 0.000 026 002 242 34 \\
        300 & 0.088 917 916 22 & --3.819 124 212 76 & 0.007 444 376 341 & 0.000 026 002 242 60 \\
        400 & 0.088 917 954 67 & --3.819 124 127 57 & 0.007 444 377 506 & 0.000 026 002 242 69 \\
        500 & 0.088 917 987 25 & --3.819 124 051 45 & 0.007 444 377 944 & 0.000 026 002 242 73 \\
        600 & 0.088 917 991 31 & --3.819 124 040 42 & 0.007 444 378 105 & 0.000 026 002 242 74 \\
        700 & 0.088 917 996 69 & --3.819 124 027 84 & 0.007 444 378 113 & 0.000 026 002 242 74 \\
        800 & 0.088 917 996 81 & --3.819 124 027 47 & 0.007 444 378 123 & 0.000 026 002 242 74 \\
        \hline\hline
    \end{tabular}
\end{table}

\clearpage
\subsubsection{\texorpdfstring{Optimization of auxiliary basis sets targeting $\ev{V_\inst L_{++} V_\inst}$}{Optimization of auxiliary basis sets targeting <V\_I L\_{++} V\_I>}}
\noindent
With a fixed reference state $\Phi$ expressed on a medium-size basis, a small $\qty{h_\mu}_{\mu=1}^{N_\text{aux}}$ auxiliary ECG basis set was optimized for the non-relativistic analogue of the required expectation value:
\begin{align}
    \ev{V_\inst L_{++} V_\inst}{\Phi_\nopair}
    \rightarrow
    \ev{V_\C^2}{\Phi}
    \approx
    \sum_{\mu\nu}
    \mel{\Phi}{V_\C}{h_\mu}
    \qty(S^{-1})_{\mu\nu}
    \mel{h_\nu}{V_\C}{\Phi}
    \label{eq:aux_opt}
\end{align}
with $V_\C=\frac{\alpha}{r_{12}}$ and $S_{\mu\nu}=\braket{h_\mu}{h_\nu}$. The auxiliary basis sets were then merged into the original basis sets. For a finite set of functions $\qty{h_\mu}_{\mu=1}^{N_\text{aux}}$, $\sum_{\mu\nu}\mel{\Phi}{A^\dagger}{h_\mu}\qty(S^{-1})_{\mu\nu}\mel{h_\nu}{A}{\Phi}$ is a rigorous lower bound to $\ev{A^\dagger A}{\Phi}$, so it can be used to variationally improve on the approximation of $\ev{A^\dagger A}{\Phi}$. This can be seen via the L\"owdin orthonormalization of $\qty{h_\mu}$:
\begin{align}
    \sum_{\mu\nu}
    \mel{\Phi}{A^\dagger}{h_\mu}
    \qty(S^{-1})_{\mu\nu}
    \mel{h_\nu}{A}{\Phi}
    =
    \sum_{\mu}
    \mel{\Phi}{A^\dagger}{h_\mu'}
    \mel{h_\mu'}{A}{\Phi}
    \leq
    \ev{A^\dagger A}{\Phi}
    \;,
\end{align}
where
\begin{align}
    \ket{h_\mu'}
    =
    \sum_\nu
    \qty(S^{-\frac{1}{2}})_{\nu\mu}
    \ket{h_\nu}
    \;.
\end{align}
\begin{table}[h]
    \centering
    \caption{Improvement of expectation values involving $L_{++}$ due to basis set extension for He 1 $^1S_0$.}
    \begin{tabular}{l|l|l|l||l|l|l}
        \hline\hline
        &
        \multicolumn{3}{c||}{$\ev{V_\inst L_{++} V_\inst} \ / \ \Eh^2$} &
        \multicolumn{3}{c}{$2\Re\ev{\qty(\Mcal+\Ucal) L_{++} V_\inst} \ / \ \Eh^2$} \\
        \hline
        \multicolumn{1}{c|}{$N_\text{b}$} &
        \multicolumn{1}{c|}{$N_\text{aux}=0$} &
        \multicolumn{1}{c|}{$N_\text{aux}=10$} &
        \multicolumn{1}{c||}{$N_\text{aux}=50$} &
        \multicolumn{1}{c|}{$N_\text{aux}=0$} &
        \multicolumn{1}{c|}{$N_\text{aux}=10$} &
        \multicolumn{1}{c}{$N_\text{aux}=50$} \\
        \hline
        100  & 1.466 628 27 & 1.466 643 125 & 1.469 757 910 & --22.322 237 078 & --22.322 239 331 & --22.321 192 050 \\
        200  & 1.469 615 92 & 1.469 616 679 & 1.470 213 415 & --22.320 864 740 & --22.320 860 578 & --22.320 776 911 \\
        300  & 1.470 678 63 & 1.470 679 280 & 1.470 687 197 & --22.320 682 741 & --22.320 681 313 & --22.320 680 221 \\
        400  & 1.470 873 37 & 1.470 873 677 & 1.470 876 085 & --22.320 666 882 & --22.320 666 233 & --22.320 665 678 \\
        500  & 1.470 959 38 & 1.470 959 667 & 1.470 959 787 & --22.320 661 107 & --22.320 660 536 & --22.320 660 256 \\
        600  & 1.470 962 42 & 1.470 962 617 & 1.470 962 669 & --22.320 660 428 & --22.320 660 035 & --22.320 659 920 \\
        700  & 1.470 963 78 & 1.470 963 964 & 1.470 963 988 & --22.320 660 070 & --22.320 659 703 & --22.320 659 669 \\
        800  & 1.470 964 08 & 1.470 964 265 & 1.470 964 289 & --22.320 660 031 & --22.320 659 670 & --22.320 659 641 \\
        900  & 1.470 964 22 & 1.470 964 398 & 1.470 964 419 & --22.320 659 979 & --22.320 659 632 & --22.320 659 614 \\
        1000 & 1.470 964 35 & 1.470 964 517 & 1.470 964 533 & --22.320 659 931 & --22.320 659 600 & --22.320 659 595 \\
        \hline\hline
    \end{tabular}
\end{table}

\clearpage
\subsection{\texorpdfstring{Electron-nucleus Breit interaction $\ev{B_\text{en}}$}{Electron-nucleus Breit interaction < B\_en >}}
\noindent
The gradient $\bnabla_\bR$ appearing in $B_\text{en}$ was implemented as a central numerical first derivative according to \eqref{eq:num_1st_deriv}. First derivatives remained a lot more stable with the decrease of $\delta$ than second derivatives.
\begin{table}[h]
    \centering
    \caption{Convergence of the npDCB-$B_\text{en}$ correction ($\alpha^2\frac{m}{M}\Eh$) for He 1 $^1S_0$.}
    \begin{tabular}{l|l|l|l|l|l|l}
        \hline\hline
        &\multicolumn{6}{c}{$-\lg{\qty(\delta/\text{bohr})}$} \\
        \hline
        \multicolumn{1}{c|}{$N_\text{b}$} &
        \multicolumn{1}{c|}{4} &
        \multicolumn{1}{c|}{5} &
        \multicolumn{1}{c|}{6} &
        \multicolumn{1}{c|}{7*} &
        \multicolumn{1}{c|}{8} &
        \multicolumn{1}{c}{9} \\
        \hline
        100  & --22.654 164 0789 & --22.654 166 3815 & --22.654 166 4046 & --22.654 166 4048 & --22.654 166 4048 & --22.654 166 4048 \\
        200  & --22.654 205 6947 & --22.654 208 9052 & --22.654 208 9379 & --22.654 208 9382 & --22.654 208 9382 & --22.654 208 9382 \\
        300  & --22.654 206 5846 & --22.654 209 7893 & --22.654 209 8219 & --22.654 209 8222 & --22.654 209 8222 & --22.654 209 8222 \\
        400  & --22.654 206 5697 & --22.654 209 7720 & --22.654 209 8046 & --22.654 209 8049 & --22.654 209 8049 & --22.654 209 8049 \\
        500  & --22.654 206 7447 & --22.654 210 0010 & --22.654 210 0343 & --22.654 210 0346 & --22.654 210 0346 & --22.654 210 0346 \\
        600  & --22.654 206 7090 & --22.654 209 9544 & --22.654 209 9876 & --22.654 209 9879 & --22.654 209 9879 & --22.654 209 9879 \\
        700  & --22.654 207 0846 & --22.654 210 5165 & --22.654 210 5522 & --22.654 210 5525 & --22.654 210 5525 & --22.654 210 5525 \\
        800  & --22.654 207 0942 & --22.654 210 5246 & --22.654 210 5603 & --22.654 210 5606 & --22.654 210 5606 & --22.654 210 5606 \\
        900  & --22.654 207 1026 & --22.654 210 5385 & --22.654 210 5742 & --22.654 210 5746 & --22.654 210 5746 & --22.654 210 5746 \\
        1000 & --22.654 207 1193 & --22.654 210 5563 & --22.654 210 5920 & --22.654 210 5923 & --22.654 210 5923 & --22.654 210 5923 \\
        \hline\hline
    \end{tabular}
    \begin{flushleft}
    {\footnotesize
        * The optimal choice is $\delta=10^{-7}\:\text{bohr}$, this setting was used for the $\alpha$-scaling process.
    }
    \end{flushleft}
\end{table}
\begin{table}[h]
    \centering
    \caption{Convergence of the npDCB-$B_\text{en}$ correction ($\alpha^2\frac{m}{M}\Eh$) for He 2 $^1S_0$.}
    \begin{tabular}{l|l|l|l|l|l|l}
        \hline\hline
        &\multicolumn{6}{c}{$-\lg{\qty(\delta/\text{bohr})}$} \\
        \hline
        \multicolumn{1}{c|}{$N_\text{b}$} &
        \multicolumn{1}{c|}{4} &
        \multicolumn{1}{c|}{5} &
        \multicolumn{1}{c|}{6} &
        \multicolumn{1}{c|}{7*} &
        \multicolumn{1}{c|}{8} &
        \multicolumn{1}{c}{9} \\
        \hline
        100  & --16.661 990 3346 & --16.661 991 7835 & --16.661 991 7980 & --16.661 991 7981 & --16.661 991 7981 & --16.661 991 7981 \\
        200  & --16.662 093 2760 & --16.662 095 3583 & --16.662 095 3792 & --16.662 095 3794 & --16.662 095 3794 & --16.662 095 3794 \\
        300  & --16.662 096 1852 & --16.662 098 5668 & --16.662 098 5912 & --16.662 098 5914 & --16.662 098 5914 & --16.662 098 5914 \\
        400  & --16.662 096 2878 & --16.662 098 6658 & --16.662 098 6902 & --16.662 098 6904 & --16.662 098 6904 & --16.662 098 6904 \\
        500  & --16.662 096 2838 & --16.662 098 6756 & --16.662 098 7001 & --16.662 098 7003 & --16.662 098 7003 & --16.662 098 7003 \\
        600  & --16.662 096 3743 & --16.662 098 7760 & --16.662 098 8006 & --16.662 098 8009 & --16.662 098 8009 & --16.662 098 8009 \\
        700  & --16.662 096 3746 & --16.662 098 8064 & --16.662 098 8314 & --16.662 098 8317 & --16.662 098 8317 & --16.662 098 8317 \\
        800  & --16.662 096 3871 & --16.662 098 8101 & --16.662 098 8350 & --16.662 098 8353 & --16.662 098 8353 & --16.662 098 8353 \\
        900  & --16.662 096 3831 & --16.662 098 8075 & --16.662 098 8324 & --16.662 098 8327 & --16.662 098 8327 & --16.662 098 8327 \\
        1000 & --16.662 096 3513 & --16.662 098 7846 & --16.662 098 8097 & --16.662 098 8099 & --16.662 098 8100 & --16.662 098 8100 \\
        \hline\hline
    \end{tabular}
    \begin{flushleft}
    {\footnotesize
        * The optimal choice is $\delta=10^{-7}\:\text{bohr}$, this setting was used for the $\alpha$-scaling process.
    }
    \end{flushleft}
\end{table}
\begin{table}[h]
    \centering
    \caption{Convergence of the npDCB-$B_\text{en}$ correction ($\alpha^2\frac{m}{M}\Eh$) for He 2 $^3S_1$.}
    \begin{tabular}{l|l|l|l|l|l|l}
        \hline\hline
        &\multicolumn{6}{c}{$-\lg{\qty(\delta/\text{bohr})}$} \\
        \hline
        \multicolumn{1}{c|}{$N_\text{b}$} &
        \multicolumn{1}{c|}{4} &
        \multicolumn{1}{c|}{5} &
        \multicolumn{1}{c|}{6} &
        \multicolumn{1}{c|}{7*} &
        \multicolumn{1}{c|}{8} &
        \multicolumn{1}{c}{9} \\
        \hline
        100 & --16.910 729 2904 & --16.910 731 1984 & --16.910 731 2175 & --16.910 731 2177 & --16.910 731 2177 & --16.910 731 2177 \\
        200 & --16.910 736 2494 & --16.910 738 5293 & --16.910 738 5524 & --16.910 738 5526 & --16.910 738 5526 & --16.910 738 5526 \\
        300 & --16.910 736 8190 & --16.910 739 2474 & --16.910 739 2723 & --16.910 739 2726 & --16.910 739 2726 & --16.910 739 2726 \\
        400 & --16.910 736 8608 & --16.910 739 2902 & --16.910 739 3152 & --16.910 739 3154 & --16.910 739 3154 & --16.910 739 3154 \\
        500 & --16.910 737 0829 & --16.910 739 7097 & --16.910 739 7377 & --16.910 739 7380 & --16.910 739 7380 & --16.910 739 7380 \\
        600 & --16.910 737 0875 & --16.910 739 7152 & --16.910 739 7432 & --16.910 739 7435 & --16.910 739 7435 & --16.910 739 7435 \\
        700 & --16.910 737 0890 & --16.910 739 7142 & --16.910 739 7423 & --16.910 739 7425 & --16.910 739 7425 & --16.910 739 7425 \\
        800 & --16.910 737 0894 & --16.910 739 7150 & --16.910 739 7430 & --16.910 739 7433 & --16.910 739 7433 & --16.910 739 7433 \\
        \hline\hline
    \end{tabular}
    \begin{flushleft}
    {\footnotesize
        * The optimal choice is $\delta=10^{-7}\:\text{bohr}$, this setting was used for the $\alpha$-scaling process.
    }
    \end{flushleft}
\end{table}

\clearpage
\subsection{Fine-structure constant-dependence of the npDCB-DBOC}
\noindent
The nuclear kinetic energy and electron--nucleus Breit terms of the npDCB-DBOC were calculated for the three lowest $S$ states of helium, using the largest ECG basis set in all cases, at different, modified values of the fine-structure constant ($\alpha$-scaling). The CODATA 2022 recommended physical value of $\alpha^{-1}=137.035999177$ \cite{CODATA2022} was shifted according to $\alpha_n=\qty(\alpha^{-1}+n)^{-1}$ with $n\in\qty{-100,-75,-50,-25,0,25,50,75,100}$. The $\alpha$-dependence of the npDCB-DBOC was then estimated by fitting the function $F\qty(\alpha) = c_0 + c_2\alpha^2 + c_3\alpha^3 + c_4\alpha^4 + c_{4,1}\alpha^4\ln{(\alpha)}$ in units of $\frac{m}{M}\Eh$. The parameter estimates obtained by multiple linear regression are listed in the tables below, with the corresponding fit uncertainties in parentheses. Both basis set incompleteness and truncation of the $\alpha$ expansion (fitting function) can contribute to the deviations from the nrQED results.
Direct comparison to nrQED literature results is possible for $c_0$ (non-relativistic recoil correction $E_M^{(2)}$) and $c_2$ (leading-order relativistic recoil correction $E_M^{(4)}$) for all states calculated. Additionally, literature values can be produced for the non-retarded, non-radiative part of $E_M^{(5)}$, labelled $E_M^{(5)}\qty(\DCB)$, which provides comparison for $c_3$. 
The small non-zero fitted values of $c_3$ and $c_{4,1}$ for the triplet state (Table~\ref{tab:2tSfit}) may reflect residual basis-set and fit-truncation errors.

Illustrative $\alpha$-scaling results are also presented for the non-interacting ground state of helium, based on the fits $\langle\frac{\boldsymbol{P}^2}{2M}\rangle=c_0+c_2\alpha^2+c_4\alpha^4+c_6\alpha^6$ and $-\langle B_\text{en}\rangle/\alpha^2=c_2+c_4\alpha^2+c_6\alpha^4+c_8\alpha^6$. 
Based on Eqs. (\ref{eq:p2}) and (\ref{eq:breit}), the corresponding Taylor expansion coefficients should coincide, which is checked numerically (Table~\ref{tab:nonint_scaling}). The table shows once again the improved accuracy of the relDr representation of $\langle\frac{\boldsymbol{P}^2}{2M}\rangle$ over the direct evaluation, as the former results in a much more accurate $c_2$ coefficient.

\begin{table}[h]
    \centering
    \caption{nrDBOC and npDCB-DBOC $\alpha$-scaling results ($\frac{m}{M}\Eh$) for He 1 $^1S_0$. $N_\text{b}$ = 1000.}
    \begin{tabular}{c|lrlrlrlrlr}
        \hline\hline
        &
        \multicolumn{2}{c}{$c_0$} &
        \multicolumn{2}{c}{$c_2$} &
        \multicolumn{2}{c}{$c_3$} &
        \multicolumn{2}{c}{$c_4$} &
        \multicolumn{2}{c}{$c_{4,1}$} \\
        \hline
        nrDBOC &
        3.062 793 852 123$^a$ &&
                              &&
                              &&
                              &&
                              &\\
        npDCB-DBOC &
        3.062 793 852 094 8(4) &&
        --2.159 394 86(5)      &&
        --1.574 74(1)          &&
        5.833 1(8)             &&
        1.763 7(3)             &\\
        \hline
        Literature & 
        3.062 793 852     & \cite{PaYePa17} &
        --2.159 371 705   & \cite{PaYePa17} &
        --1.578 14$^b$    &  &
        [21.317 47]$^c$   & \cite{PaYePa17} &
        1.041 02          & \cite{PaYePa17} \\
        \hline\hline
    \end{tabular}
    \begin{flushleft}
    {\footnotesize
        $^a$ See \tabref{tab:DBOC_final_total}.\\
        $^b$ Using \eqref{eq:E^(5)_M(DCB)} and $\delta_M\langle Q_2\rangle/(4\pi)\approx-0.331$ 365 8 (from Table III of Ref. \cite{PaYePa17}). Note that the total coefficient including radiative contributions is --96.293 88 \cite{YePa10}.\\
        $^c$ Non-radiative subtotal from Table~IV of Ref.~\cite{PaYePa17} with the logarithmic contribution subtracted, included for orientation only.\\
    }
    \end{flushleft}
\end{table}
\begin{table}[h]
    \centering
    \caption{nrDBOC and npDCB-DBOC $\alpha$-scaling results ($\frac{m}{M}\Eh$) for He 2 $^1S_0$. $N_\text{b}$ = 1000.}
    \begin{tabular}{c|lrlrlrlrlr}
        \hline\hline
        &
        \multicolumn{2}{c}{$c_0$} &
        \multicolumn{2}{c}{$c_2$} &
        \multicolumn{2}{c}{$c_3$} &
        \multicolumn{2}{c}{$c_4$} &
        \multicolumn{2}{c}{$c_{4,1}$} \\
        \hline
        nrDBOC &
        2.155 477 910 31$^a$ &&
                             &&
                             &&
                             &&
                             &\\
        npDCB-DBOC &
        2.155 477 910 303 2(1) &&
        --0.069 634 52(1)      &&
        --0.114 437(3)         &&
        0.339 7(2)             &&
        0.137 51(7)            &\\
        \hline
        Literature &
        2.155 477 910   & \cite{PaYePa17} &
        --0.069 625 849 & \cite{PaYePa17} &
        --0.115 160$^b$ &  &
        [1.803 96]$^c$  & \cite{PaYePa17} &
        0.075 97        & \cite{PaYePa17} \\
        \hline\hline
    \end{tabular}
    \begin{flushleft}
    {\footnotesize
        $^a$ See \tabref{tab:DBOC_final_total}.\\
        $^b$ Using \eqref{eq:E^(5)_M(DCB)} and $\delta_M\langle Q_2\rangle/(4\pi)\approx-0.024$ 180 4 (from Table III of Ref. \cite{PaYePa17}). Note that the total coefficient including radiative contributions is --68.568 57 \cite{YePa10}.\\
        $^c$ Non-radiative subtotal from Table~IV of Ref.~\cite{PaYePa17} with the logarithmic contribution subtracted.
    }
    \end{flushleft}
\end{table}
\begin{table}[h]
    \centering
    \caption{nrDBOC and npDCB-DBOC $\alpha$-scaling results ($\frac{m}{M}\Eh$) for He 2 $^3S_1$. $N_\text{b}$ = 800. \label{tab:2tSfit}}
    \begin{tabular}{c|lrlrllrl}
        \hline\hline
        &
        \multicolumn{2}{c}{$c_0$} &
        \multicolumn{2}{c}{$c_2$} &
        \multicolumn{1}{c}{$c_3$} &
        \multicolumn{2}{c}{$c_4$} &
        \multicolumn{1}{c}{$c_{4,1}$} \\
        \hline
        nrDBOC &
        2.182 671 508 943 1$^a$ &&
                                &
                                &&
                                \\
        npDCB-DBOC &
        2.182 671 508 943 18(2) &&
        0.089 185 037(2)        &&
        0.000 002 3(4)          &
        0.204 27(3)             &&
        --0.000 23(1)           \\
        \hline
        Literature &
        2.182 671 509  & \cite{PaYePa16} &
        0.089 185 018  & \cite{PaYePa16} &
        0$^b$          & 
        [0.175 72]$^c$ & \cite{PaYePa16} &
        \wsp0$^d$      \\
        \hline\hline
    \end{tabular}
    \begin{flushleft}
    {\footnotesize
        $^a$ See \tabref{tab:DBOC_final_total}.\\
        $^b$ Using \eqref{eq:E^(5)_M(DCB)}, vanishes due to $\delta(\br_{12})$. The full nrQED recoil coefficient at this order is --69.062 09 \cite{YePa10}.\\
        $^c$ Non-radiative subtotal, included for orientation only.\\
        $^d$ Vanishes due to $\delta(\br_{12})$.
    }
    \end{flushleft}
\end{table}
\begin{table}[h]
    \centering
    \caption{
    Deviations from the reference values in MHz for $^4$He ($M/m=7294.29954171$~\cite{CODATA2022}).
    The reference values are taken from Refs.~\cite{PaYePa16,PaYePa17} for $E_M^{(4)}$
    and obtained using \eqref{eq:E^(5)_M(DCB)} for $E_M^{(5)}\qty(\DCB)$.}
    \label{tab:nrQED_deviations}
    \begin{tabular}{l|l|l|l}
        \hline\hline
        \multicolumn{1}{c}{} &
        \multicolumn{1}{|c}{1 $^1S_0$} &
        \multicolumn{1}{|c}{2 $^1S_0$} &
        \multicolumn{1}{|c}{2 $^3S_1$} \\
        \hline
        $E_M^{(4)}-c_2\alpha^2\frac{m}{M}\Eh$ &
            \wsp0.001 1 & \wsp0.000 42 & --0.000 000 9 \\
        $E_M^{(5)}\qty(\DCB)-c_3\alpha^3\frac{m}{M}\Eh$ &
            --0.001 2 & --0.000 25     & --0.000 000 8 \\
        \hline\hline
    \end{tabular}
\end{table}

\begin{table}[h]
    \centering
    \caption{Numerical accuracy and convergence test based on the $\alpha$-scaling of the recoil contributions for the non-interacting He 1 $^1S_0$ state (in units of $\frac{m}{M}\Eh$). $N_\text{b}$ = 400. See also Table~\ref{tab:nonint} and Sec.~\ref{sec:nonint}. \label{tab:nonint_scaling}
    }
    \begin{tabular}{c|llllllllll}
        \hline\hline
        &
        \multicolumn{2}{c}{$c_0$} &
        \multicolumn{2}{c}{$c_2$} &
        \multicolumn{1}{c}{$c_4$} &
        \multicolumn{2}{c}{$c_6$} &
        \multicolumn{2}{c}{$c_8$} \\
        \hline
        $\langle\frac{\boldsymbol{P{^2}}}{2M}\rangle_\text{direct}$ & 3.999 999 999 957 4(9) & & 31.996 525 02(2) & & 191.826 4(1) & & 1090.3(1) & & - & \\
        $\langle\frac{\boldsymbol{P{^2}}}{2M}\rangle_\text{relDr}$ & 3.999 999 999 957 4(9) & & 31.999 997 86(2) & & 191.952 5(1) & & 1092.7(1) & & - & \\
        $-\langle B_\text{en}\rangle$ & - & & 31.999 998 819 543(3) & & 191.960 417 93(9) & & 1086.285 2(4) & & 6005.0(4) &  \\\hline
        Reference$^a$ & 4 & & 32 & & 192 & & 1088 & & 6016 & \\
        \hline\hline
    \end{tabular}
\begin{flushleft}
    {\footnotesize
        $^a$ From the Taylor expansion of Eqs. (\ref{eq:p2}) and (\ref{eq:breit}) (analytic results from the one-electron Dirac theory).
    }
    \end{flushleft}    
\end{table}

\clearpage
\section{Summary and conclusion}
\noindent
Nuclear-motion corrections were derived to the $N$-electron no-pair Dirac--Coulomb--Breit (DCB) equation for atoms. Starting from an ($N+1$)-fermion equation, a Born--Oppenheimer (BO)-like approximation was proposed. 
A free-particle Foldy--Wouthuysen (FW) transformation was applied only to the nucleus, 
retaining the nuclear-spin-independent recoil terms up to first order in $m/M$. With the electronic positive-energy projectors chosen in the Furry picture, we obtained the electronic no-pair equation in the nuclear Coulomb field and a correction to the BO electronic energy applicable to point nuclei regardless of their spin. 

This relativistic version of the diagonal BO correction (DBOC) was evaluated for the helium atom ($N=2$) using the correlated relativistic wave function resulting from the variational numerical solution of the two-electron no-pair DCB equation. Wave functions were expressed on explicitly correlated Gaussian (ECG) basis functions.

Since the electron--nucleus Breit term $\ev{B_\text{en}}$ first contributes at $\alpha^2(m/M)\Eh$-order, the convergence of the total DBOC was limited by that of the nuclear kinetic energy term $\ev{T_\n}$. Direct implementation of $\bP^2=\qty(\bp_1+\bp_2)^2$ led to the appearance of disadvantageous operators in the relativistic expectation value. We therefore rewrote the expectation value of $\qty(\bp_1+\bp_2)^2$ using a method analogous to the non-relativistic Drachmanization, which we term relativistic Drachmanization (`relDr'). With the relDr implementation, the numerical values could be converged to 10--11 significant digits in the case of the 1 $^1S_0$ (ground), 2 $^1S_0$, and 2 $^3S_1$ states of the helium atom (\tabref{tab:DBOC_final_total}). The $\alpha$-scaling technique allowed for comparison to nrQED literature values for the non-relativistic and leading-order relativistic recoil energy corrections $E_M^{(2)}$ and $E_M^{(4)}$, and also (in case of the singlet states) the non-retarded, non-radiative part of $E_M^{(5)}$, labelled $E_M^{(5)}\qty(\DCB)$. Since our calculations completely lack retardation and radiative effects, for now, direct comparison to higher-order recoil corrections $E_M^{(\geq6)}$ is not possible.
The leading-order relativistic recoil corrections, $E^{(4)}_M$, agree with the nrQED literature values to within 1.2~kHz for all three states of $^4$He. For the two singlet states, a similar level of agreement is obtained for $E_M^{(5)}(\text{DCB})$ (\tabref{tab:nrQED_deviations}).

\section*{Acknowledgements}
\noindent
We thank the Momentum (Lendület) Programme of the Hungarian Academy of Sciences (LP2024-15/2024), and the Hungarian National Research, Development, and Innovation Office (NKFI 153229) for financial support. We acknowledge DKP (Hungary) for awarding us access to the Komondor HPC facility.

\clearpage
\vspace{0.5cm}
%

\clearpage
\setcounter{section}{0}
\setcounter{figure}{0}
\setcounter{table}{0}
\setcounter{equation}{0}
\renewcommand{\thesection}{S\arabic{section}}
\renewcommand{\thefigure}{S\arabic{figure}}
\renewcommand{\thetable}{S\arabic{table}}
\renewcommand{\theequation}{S\arabic{equation}}

\begin{center}
    {\large \bfseries Supplementary Material \\ Relativistic recoil corrections for the helium atom from no-pair Dirac-Coulomb-Breit computations \par}
    \vspace{0.8em}
    {\large Ádám Nonn$^{1,*}$, Ádám Margócsy$^{1}$, Edit Mátyus$^{1}$ \par}
    \vspace{0.4em}
    {\small \itshape 
        $^1$MTA–ELTE Lendület `Momentum' Molecular Quantum electro-Dynamics Research Group, Institute of Chemistry, Eötvös Loránd University, Pázmány Péter sétány 1/A, Budapest, H-1117, Hungary \\
        $^*$edit.matyus@ttk.elte.hu \par
    }
    \vspace{1.2em}
\end{center}

\section{ECG basis set convergence tables}
\noindent
The ECG basis sets were optimized for the non-relativistic BO electronic energy $E_\infty^{(2)}$ of each state using quadruple-precision floating-point real numbers.
\begin{table}[h]
    \centering
    \caption{Convergence of the non-relativistic and npDCB energy ($\Eh$) for He 1 $^1S_0$.}
    \begin{tabular}{c|l|l}
        \hline\hline
        $N_b$ &
        \multicolumn{1}{c|}{$E_\infty^{(2)}$} &
        \multicolumn{1}{c}{npDCB eigenvalue} \\
        \hline
            100  & --2.903 724 327 112 6390 & --2.903 828 054 733 7774 \\
            200  & --2.903 724 375 067 1817 & --2.903 828 118 697 0700 \\
            300  & --2.903 724 376 898 8214 & --2.903 828 122 621 1807 \\
            400  & --2.903 724 376 992 2685 & --2.903 828 122 887 4234 \\
            500  & --2.903 724 377 019 3490 & --2.903 828 122 978 6816 \\
            600  & --2.903 724 377 024 3697 & --2.903 828 122 985 7860 \\
            700  & --2.903 724 377 028 7118 & --2.903 828 122 994 7419 \\
            800  & --2.903 724 377 029 1193 & --2.903 828 122 995 3367 \\
            900  & --2.903 724 377 029 6239 & --2.903 828 122 996 0752 \\
            1000 & --2.903 724 377 030 1335 & --2.903 828 122 996 7705 \\
        \hline
        Literature \cite{AzBeKo18} & --2.903 724 377 034 1196 \dots &\\
        \hline\hline
    \end{tabular}
\end{table}
\begin{table}[h]
    \centering
    \caption{Convergence of the non-relativistic and npDCB energy ($\Eh$) for He 2 $^1S_0$.}
    \begin{tabular}{c|l|l}
        \hline\hline
        $N_b$ &
        \multicolumn{1}{c|}{$E_\infty^{(2)}$} &
        \multicolumn{1}{c}{npDCB eigenvalue} \\
        \hline
            100  & --2.145 973 962 668 2907 & --2.146 082 273 962 1687 \\
            200  & --2.145 974 039 264 7921 & --2.146 082 354 654 7424 \\
            300  & --2.145 974 045 661 8172 & --2.146 082 363 137 8969 \\
            400  & --2.145 974 045 946 8754 & --2.146 082 363 577 8051 \\
            500  & --2.145 974 045 991 5727 & --2.146 082 363 637 4647 \\
            600  & --2.145 974 046 010 5757 & --2.146 082 363 659 1098 \\
            700  & --2.145 974 046 022 3374 & --2.146 082 363 673 7091 \\
            800  & --2.145 974 046 025 2761 & --2.146 082 363 677 2134 \\
            900  & --2.145 974 046 028 1976 & --2.146 082 363 680 9404 \\
            1000 & --2.145 974 046 031 0655 & --2.146 082 363 684 8025 \\
        \hline
        Literature \cite{AzBeKo18} & --2.145 974 046 054 4174 \dots &\\
        \hline\hline
    \end{tabular}
\end{table}
\begin{table}[h]
    \centering
    \caption{Convergence of the non-relativistic and npDCB energy ($\Eh$) for He 2 $^3S_1$.}
    \begin{tabular}{c|l|l}
        \hline\hline
        $N_b$ &
        \multicolumn{1}{c|}{$E_\infty^{(2)}$} &
        \multicolumn{1}{c}{npDCB eigenvalue} \\
        \hline
            100         & --2.175 229 375 058 5882 & --2.175 344 648 644 2644 \\
            200         & --2.175 229 378 175 9751 & --2.175 344 651 837 2570 \\
            300         & --2.175 229 378 226 2964 & --2.175 344 651 892 6270 \\
            400         & --2.175 229 378 232 9883 & --2.175 344 651 899 6576 \\
            500         & --2.175 229 378 235 5480 & --2.175 344 651 904 3168 \\
            600         & --2.175 229 378 235 8890 & --2.175 344 651 904 6910 \\
            700         & --2.175 229 378 236 1290 & --2.175 344 651 904 9402 \\
            800         & --2.175 229 378 236 1978 & --2.175 344 651 905 0134 \\
        \hline
        Literature \cite{AzBeKo18} & --2.175 229 378 236 7913 \dots &\\
        \hline\hline
    \end{tabular}
\end{table}

\clearpage
\section{Fine-structure constant-dependence of the npDCB energy}
\noindent
The npDCB energy was calculated for the three lowest $S$ states of helium, using the largest ECG basis set in all cases, at different, modified values of the fine-structure constant ($\alpha$-scaling). The CODATA 2022 recommended physical value of $\alpha^{-1}=137.035999177$ \cite{CODATA2022} was shifted according to $\alpha_n=\qty(\alpha^{-1}+n)^{-1}$ with $n\in\qty{-100,-75,-50,-25,0,25,50,75,100}$. The $\alpha$-dependence of the npDCB energy was then estimated by fitting the function $F\qty(\alpha) = c_0 + c_2\alpha^2 + c_3\alpha^3 + c_4\alpha^4 + c_{4,1}\alpha^4\ln{(\alpha)}$ in units of $\Eh$. The parameter estimates obtained by multiple linear regression are listed in the tables below, with the corresponding fit uncertainties in parentheses. Both basis set incompleteness and truncation of the $\alpha$ expansion (fitting function) can contribute to the deviations from the nrQED results.

The following formula can be derived for the no-pair DCB energy of a two-electron system:
\begin{align}
 E_\nopair=E^{(2)}_\infty+\ev{H_\text{BP}}_\text{nr}+\left(\frac{19}{3}-\frac{\pi}{2}\right)\frac{\alpha^2}{m^2}\ev{\delta\qty(\br_{12})}_\text{nr}+\order{m\alpha^6\ln{(\alpha)}} \:.
 \label{eq:nrQED_E_np}
\end{align}
Naturally, $\ev{\delta\qty(\br_{12})}_\text{nr}=0$ for triplet states, in which case the error term is also only $\order{m\alpha^6}$.
\begin{table}[h]
    \centering
    \caption{npDCB energy $\alpha$-scaling results ($\Eh$) for He 1 $^1S_0$. $N_b$ = 1000.}
    \begin{tabular}{c|lrlrlrlrlr}
        \hline\hline
        &
        \multicolumn{2}{c}{$c_0$} &
        \multicolumn{2}{c}{$c_2$} &
        \multicolumn{2}{c}{$c_3$} &
        \multicolumn{2}{c}{$c_4$} &
        \multicolumn{2}{c}{$c_{4,1}$} \\
        \hline
        This work &
        --2.903 724 377 020 9(4) &&
        --1.951 751 31(5)        &&
        0.505 79(1)              &&
        --5.750 4(8)             &&
        --0.514 9(3)             &\\
        \hline
        Literature* &
        --2.903 724 377 034 1196 & \cite{AzBeKo18} &
        --1.951 754 768          & \cite{PaYePa17} &
        0.506 47$^a$             &  &
        [--3.030]$^b$            & \cite{Pa06a} &
        --0.334$^a$              &  \\
        \hline\hline
    \end{tabular}
    \begin{flushleft}
    {\footnotesize
        * Literature values known to more digits.\\
        $^a$ Using \eqref{eq:nrQED_E_np} and $\ev{\delta\qty(\br_{12})}_\text{nr}\approx0.106$ 345 4 \cite{Dr88nucl}.\\
        $^b$ $E_Q + E_A'$.
    }
    \end{flushleft}
\end{table}
\begin{table}[h]
    \centering
    \caption{npDCB energy $\alpha$-scaling results ($\Eh$) for He 2 $^1S_0$. $N_b$ = 1000.}
    \begin{tabular}{c|lrlrlrlrlr}
        \hline\hline
        &
        \multicolumn{2}{c}{$c_0$} &
        \multicolumn{2}{c}{$c_2$} &
        \multicolumn{2}{c}{$c_3$} &
        \multicolumn{2}{c}{$c_4$} &
        \multicolumn{2}{c}{$c_{4,1}$} \\
        \hline
        This work &
        --2.145 974 046 035(1) &&
        --2.034 164 5(1)       &&
        0.040 46(3)            &&
        --4.364(2)             &&
        --0.073 1(8)           &\\
        \hline
        Literature* &
        --2.145 974 046 054 4174 & \cite{AzBeKo18} &
        --2.034 167 340          & \cite{PaYePa17} &
        0.041 19$^a$             &  &
        [--3.970]$^b$            & \cite{Pa06a} &
        --0.027 2$^a$            &  \\
        \hline\hline
    \end{tabular}
    \begin{flushleft}
    {\footnotesize
        * Literature values known to more digits.\\
        $^a$ Using \eqref{eq:nrQED_E_np} and $\ev{\delta\qty(\br_{12})}_\text{nr}\approx0.008$ 648 4 \cite{Dr88nucl}.\\
        $^b$ $E_Q + E_A'$.
    }
    \end{flushleft}
\end{table}
\begin{table}[h]
    \centering
    \caption{npDCB energy $\alpha$-scaling results ($\Eh$) for He 2 $^3S_1$. $N_b$ = 800. Each row corresponds to a separate fit, with blank entries indicating terms omitted from the fit.}
    \resizebox{\linewidth}{!}{%
    \begin{tabular}{c|lrlrlrlrlrlrlr}
        \hline\hline
        &
        \multicolumn{2}{c}{$c_0$} &
        \multicolumn{2}{c}{$c_2$} &
        \multicolumn{2}{c}{$c_3$} &
        \multicolumn{2}{c}{$c_4$} &
        \multicolumn{2}{c}{$c_{4,1}$} &
        \multicolumn{2}{c}{$c_5$} &
        \multicolumn{2}{c}{$c_6$} \\
        \hline
        &
        --2.175 229 378 236 13(2) &&
        --2.164 477 949 5(4)      &&
                                  &&
        --4.332 185(2)            &&
                                  &&
                                  &&
        --10.708(2)               &\\
        &
        --2.175 229 378 244(1) &&
        --2.164 476 1(2)       &&
        --0.000 65(4)          &&
        --4.436(3)             &&
        --0.032(1)             &&
                               &&
                               &\\
        This work &
        --2.175 229 378 235 2(1) &&
        --2.164 478 35(3)        &&
        \wsp0.000 23(1)          &&
        --4.223(3)               &&
        \wsp0.025 3(8)           &&
        --1.23(2)                &&
                                 &\\
        &
        --2.175 229 378 236 186(2) &&
        --2.164 477 949 7(3)       &&
        \wsp0.000 002 1(1)         &&
        --4.331 52(2)              &&
        \wsp0.000 186(6)           &&
                                   &&
        --10.804(2)                &\\
        &
        --2.175 229 378 236 2000(3) &&
        --2.164 477 944 2(1)        &&
        --0.000 000 98(6)           &&
        --4.332 99(3)               &&
        --0.000 155(7)              &&
        \wsp0.016 7(3)              &&
        --10.951(3)                 &\\
        \hline
        Literature* &
        --2.175 229 378 236 7913 & \cite{AzBeKo18} &
        --2.164 477 972          & \cite{PaYePa16} &
        \wsp0$^a$                &  &
        [--4.137 7]$^b$          & \cite{Pa06b} &
        \wsp0$^c$                &  &
        [n.a.]                        & \cite{PaYePa21b} &
        [n.a.]$^d$                    & \cite{PaYePa21b} \\
        \hline\hline
    \end{tabular}
    }
    \begin{flushleft}
    {\footnotesize
        * Literature values known to more digits.\\
        $^a$ Using \eqref{eq:nrQED_E_np} and $\ev{\delta\qty(\br_{12})}_\text{nr}=0$.\\
        $^b$ $E_Q + E_A'$.\\
        $^c$ Vanishes due to $\ev{\delta\qty(\br_{12})}_\text{nr}=0$.\\
        $^d$ Only radiative part estimated.
    }
    \end{flushleft}
\end{table}

\clearpage
\section{Non-relativistic DBOC convergence tables}
A precision similar to that of the non-relativistic BO energy was reached via basis set convergence.
\noindent
\begin{table}[h]
    \centering
    \caption{Convergence of the non-relativistic DBOC ($\frac{m}{M}\Eh$) for He 1 $^1S_0$.}
    \begin{tabular}{l|l|l|l|l|l}
        \hline\hline
        &\multicolumn{5}{c}{$-\lg{\qty(\delta/\text{bohr})}$} \\
        \hline
        \multicolumn{1}{c|}{$N_b$} &
        \multicolumn{1}{c|}{5} &
        \multicolumn{1}{c|}{6} &
        \multicolumn{1}{c|}{7} &
        \multicolumn{1}{c|}{8*} &
        \multicolumn{1}{c}{9} \\
        \hline
        100  & 3.062 793 884 161 24 & 3.062 793 884 505 92 & 3.062 793 884 509 37 & 3.062 793 884 509 41 & 3.062 793 884 509 38 \\
        200  & 3.062 793 849 138 46 & 3.062 793 849 483 35 & 3.062 793 849 486 80 & 3.062 793 849 486 83 & 3.062 793 849 486 43 \\
        300  & 3.062 793 851 796 76 & 3.062 793 852 141 65 & 3.062 793 852 145 10 & 3.062 793 852 145 13 & 3.062 793 852 145 10 \\
        400  & 3.062 793 851 711 63 & 3.062 793 852 056 52 & 3.062 793 852 059 97 & 3.062 793 852 060 02 & 3.062 793 852 060 35 \\
        500  & 3.062 793 851 766 22 & 3.062 793 852 111 12 & 3.062 793 852 114 57 & 3.062 793 852 114 61 & 3.062 793 852 115 09 \\
        600  & 3.062 793 851 779 45 & 3.062 793 852 124 34 & 3.062 793 852 127 79 & 3.062 793 852 127 78 & 3.062 793 852 125 83 \\
        700  & 3.062 793 851 780 62 & 3.062 793 852 125 52 & 3.062 793 852 128 97 & 3.062 793 852 128 98 & 3.062 793 852 130 22 \\
        800  & 3.062 793 851 780 44 & 3.062 793 852 125 34 & 3.062 793 852 128 79 & 3.062 793 852 128 82 & 3.062 793 852 129 73 \\
        900  & 3.062 793 851 775 25 & 3.062 793 852 120 15 & 3.062 793 852 123 60 & 3.062 793 852 123 62 & 3.062 793 852 121 66 \\
        1000 & 3.062 793 851 774 95 & 3.062 793 852 119 86 & 3.062 793 852 123 31 & 3.062 793 852 123 33 & 3.062 793 852 121 17 \\
        \hline\hline
    \end{tabular}
    \begin{flushleft}
    {\footnotesize
        * The optimal choice is $\delta=10^{-8}\:\text{bohr}$.
    }
    \end{flushleft}
\end{table}
\begin{table}[h]
    \centering
    \caption{Convergence of the non-relativistic DBOC ($\frac{m}{M}\Eh$) for He 2 $^1S_0$.}
    \begin{tabular}{l|l|l|l|l|l}
        \hline\hline
        &\multicolumn{5}{c}{$-\lg{\qty(\delta/\text{bohr})}$} \\
        \hline
        \multicolumn{1}{c|}{$N_b$} &
        \multicolumn{1}{c|}{5} &
        \multicolumn{1}{c|}{6} &
        \multicolumn{1}{c|}{7} &
        \multicolumn{1}{c|}{8*} &
        \multicolumn{1}{c}{9} \\
        \hline
        100  & 2.155 477 828 952 66 & 2.155 477 829 169 26 & 2.155 477 829 171 42 & 2.155 477 829 171 44 & 2.155 477 829 171 45 \\
        200  & 2.155 477 900 229 20 & 2.155 477 900 446 12 & 2.155 477 900 448 29 & 2.155 477 900 448 31 & 2.155 477 900 448 32 \\
        300  & 2.155 477 908 303 84 & 2.155 477 908 520 78 & 2.155 477 908 522 95 & 2.155 477 908 522 98 & 2.155 477 908 522 97 \\
        400  & 2.155 477 909 822 79 & 2.155 477 910 039 74 & 2.155 477 910 041 91 & 2.155 477 910 041 93 & 2.155 477 910 041 92 \\
        500  & 2.155 477 910 052 46 & 2.155 477 910 269 41 & 2.155 477 910 271 58 & 2.155 477 910 271 60 & 2.155 477 910 271 57 \\
        600  & 2.155 477 909 969 55 & 2.155 477 910 186 49 & 2.155 477 910 188 66 & 2.155 477 910 188 69 & 2.155 477 910 188 72 \\
        700  & 2.155 477 910 050 83 & 2.155 477 910 267 78 & 2.155 477 910 269 95 & 2.155 477 910 269 97 & 2.155 477 910 270 11 \\
        800  & 2.155 477 910 059 96 & 2.155 477 910 276 91 & 2.155 477 910 279 08 & 2.155 477 910 279 10 & 2.155 477 910 279 37 \\
        900  & 2.155 477 910 066 14 & 2.155 477 910 283 09 & 2.155 477 910 285 26 & 2.155 477 910 285 27 & 2.155 477 910 285 61 \\
        1000 & 2.155 477 910 095 23 & 2.155 477 910 312 18 & 2.155 477 910 314 35 & 2.155 477 910 314 38 & 2.155 477 910 314 44 \\
        \hline\hline
    \end{tabular}
    \begin{flushleft}
    {\footnotesize
        * The optimal choice is $\delta=10^{-8}\:\text{bohr}$.
    }
    \end{flushleft}
\end{table}
\begin{table}[h]
    \centering
    \caption{Convergence of the non-relativistic DBOC ($\frac{m}{M}\Eh$) for He 2 $^3S_1$.}
    \begin{tabular}{l|l|l|l|l|l}
        \hline\hline
        &\multicolumn{5}{c}{$-\lg{\qty(\delta/\text{bohr})}$} \\
        \hline
        \multicolumn{1}{c|}{$N_b$} &
        \multicolumn{1}{c|}{5} &
        \multicolumn{1}{c|}{6} &
        \multicolumn{1}{c|}{7} &
        \multicolumn{1}{c|}{8*} &
        \multicolumn{1}{c}{9} \\
        \hline
        100 & 2.182 671 503 219 42 & 2.182 671 503 430 76 & 2.182 671 503 432 88 & 2.182 671 503 432 90 & 2.182 671 503 432 90 \\
        200 & 2.182 671 508 800 52 & 2.182 671 509 011 92 & 2.182 671 509 014 04 & 2.182 671 509 014 06 & 2.182 671 509 014 06 \\
        300 & 2.182 671 508 693 07 & 2.182 671 508 904 48 & 2.182 671 508 906 60 & 2.182 671 508 906 62 & 2.182 671 508 906 61 \\
        400 & 2.182 671 508 724 96 & 2.182 671 508 936 38 & 2.182 671 508 938 49 & 2.182 671 508 938 51 & 2.182 671 508 938 52 \\
        500 & 2.182 671 508 724 74 & 2.182 671 508 936 16 & 2.182 671 508 938 28 & 2.182 671 508 938 30 & 2.182 671 508 938 35 \\
        600 & 2.182 671 508 727 38 & 2.182 671 508 938 80 & 2.182 671 508 940 91 & 2.182 671 508 940 93 & 2.182 671 508 940 92 \\
        700 & 2.182 671 508 729 62 & 2.182 671 508 941 04 & 2.182 671 508 943 15 & 2.182 671 508 943 17 & 2.182 671 508 943 16 \\
        800 & 2.182 671 508 729 53 & 2.182 671 508 940 95 & 2.182 671 508 943 07 & 2.182 671 508 943 09 & 2.182 671 508 943 08 \\
        \hline\hline
    \end{tabular}
    \begin{flushleft}
    {\footnotesize
        * The optimal choice is $\delta=10^{-8}\:\text{bohr}$
    }
    \end{flushleft}
\end{table}

\clearpage
\section{Analytic ECG integrals}
\noindent
For atomic $S$ states with normalized basis functions $\Theta_\mu(\br)=N_\mu\exp\qty[-\br^\T(A_\mu\otimes1^\three)\br]$ ($A_\mu\in\mathbb{R}^{N\times N}$ being positive definite), the relevant ECG integrals to compute $\ev{\Ucal^2}$ are
\begin{align}
 \left\langle\Theta_1\left|\frac{1}{r_ar_b}\right|\Theta_2\right\rangle&=\frac{4}{\pi}\frac{S}{\sqrt{{\cal{A}}_{aa}{\cal{A}}_{bb}}}a_{ab} 
\end{align}
\begin{align}
 \left\langle\Theta_1\left|p_{ci}\frac{1}{r_ar_b}p_{ci}\right|\Theta_2\right\rangle=\frac{8}{\pi}\frac{S}{\sqrt{{\cal{A}}_{aa}{\cal{A}}_{bb}}}\Big[3a_{ab}T_{cc}-b_{ab}Q^{(1)}_{12,ab,cc}+c_{ab}Q^{(2)}_{12,ab,cc}\Big] \ ,
\end{align}
\begin{align}
 \left\langle\Theta_1\left|p_{ci}p_{dj}\frac{1}{r_ar_b}p_{ci}p_{dj}\right|\Theta_2\right\rangle=\frac{48}{\pi}\frac{S}{\sqrt{{\cal{A}}_{aa}{\cal{A}}_{bb}}}&\Bigg[a_{ab}\Big(3T_{cc}T_{dd}+2T_{cd}^2\Big)-\frac{1}{3} \, T_{cd}\Big(c_{ab}\tau^{(2)}_{ab,cd}-b_{ab}\tau^{(1)}_{ab,cd}\Big) \nonumber \\
 &+T_{cc}\Big(c_{ab}Q^{(2)}_{12,ab,dd}-b_{ab}Q^{(1)}_{12,ab,dd}\Big)+ T_{dd}\Big(c_{ab}Q^{(2)}_{12,ab,cc}-b_{ab}Q^{(1)}_{12,ab,cc}\Big) \nonumber \\
 +\frac{1}{5}d_{ab}\Big(&3Q^{(2)}_{12,ab,cc}Q^{(2)}_{12,ab,dd}+Q^{(2)}_{11,ab,cd}Q^{(2)}_{22,ab,cd}+Q^{(2)}_{12,ab,cd}Q^{(2)}_{21,ab,cd}\Big) \nonumber \\
 -\frac{1}{15}e_{ab}\Big(&3Q^{(1)}_{12,ab,cc}Q^{(2)}_{12,ab,dd}+3Q^{(2)}_{12,ab,cc}Q^{(1)}_{12,ab,dd} \nonumber \\
 &+Q^{(1)}_{11,ab,cd}Q^{(2)}_{22,ab,cd}+Q^{(2)}_{11,ab,cd}Q^{(1)}_{22,ab,cd} \nonumber \\
 &+Q^{(1)}_{12,ab,cd}Q^{(2)}_{21,ab,cd}+Q^{(2)}_{12,ab,cd}Q^{(1)}_{21,ab,cd}\Big) \nonumber \\
 +f_{ab}\Big(&V_{1,ca}V_{2,ca}V_{1,da}V_{2,da}+V_{1,cb}V_{2,cb}V_{1,db}V_{2,db}\Big) \nonumber\\
 +\frac{1}{15}g_{ab}\Big(&3(V_{1,ca}V_{2,ca}V_{1,db}V_{2,db}+V_{1,cb}V_{2,cb}V_{1,da}V_{2,da}) \nonumber \\
 &+V_{1,ca}V_{1,da}V_{2,cb}V_{2,db}+V_{1,cb}V_{1,db}V_{2,ca}V_{2,da} \nonumber \\ 
 &+V_{1,ca}V_{2,da}V_{2,cb}V_{1,db}+V_{1,cb}V_{2,db}V_{2,ca}V_{1,da} \Big)
 \Bigg] \ ,
\end{align}
where $a,b,c,d=1,2$ are the particle indices, the Cartesian components $i,j=1,2,3$ are summed over, ${\cal{A}}=(A_1+A_2)^{-1}$, and
\begin{equation}
 S=\langle\Theta_1|\Theta_2\rangle=\left(\frac{{\det(2A_1)\det(2A_2)}} {\det(A_1+A_2)^2}\right)^{3/4} \ ,
\end{equation}
\begin{align}
 T_{cd}&=(A_1 {\cal{A}}A_2)_{cd} \ , \\
 V_{\mu,ca}&=\frac{(A_\mu {\cal{A}})_{ca}}{\sqrt{{\cal{A}}_{aa}}}
 \ , \\
 Q^{(1)}_{\mu\nu,ab,cd}&=V_{\mu,ca}V_{\nu,da}+V_{\mu,cb}V_{\nu,db} \ , \\
 Q^{(2)}_{\mu\nu,ab,cd}&=\text{sgn}({\cal{A}}_{ab})\left(V_{\mu,ca}V_{\nu,db}+V_{\mu,cb}V_{\nu,da}\right) \ , \\
 \tau_{ab,cd}^{(1)}&=Q^{(1)}_{11,ab,cd}+Q^{(1)}_{22,ab,cd}-Q^{(1)}_{12,ab,cd}-Q^{(1)}_{21,ab,cd} \ , \\
 \tau_{ab,cd}^{(2)}&=Q^{(2)}_{11,ab,cd}+Q^{(2)}_{22,ab,cd}-Q^{(2)}_{12,ab,cd}-Q^{(2)}_{21,ab,cd} \ .
\end{align}
The `coefficients' $a_{ab},...,g_{ab}$ are defined as
\begin{align}
 a_{ab}&=\frac{\arcsin(x_{ab})}{x_{ab}} \ , \\
 b_{ab}&=\frac{1}{\sqrt{1-x^2_{ab}}} \ , \\
 c_{ab}&=\frac{1}{x_{ab}}\left[\frac{1}{\sqrt{1-x^2_{ab}}}-\frac{\arcsin(x_{ab})}{x_{ab}}\right] \ , \\
 d_{ab}&=\frac{1}{x_{ab}^2}\left[\frac{\arcsin(x_{ab})}{x_{ab}}-\frac{1}{\sqrt{1-x^2_{ab}}}+\frac{1}{3}\frac{x_{ab}^2}{(1-x_{ab}^2)^{3/2}}\right] \ , \\
 e_{ab}&=\frac{x_{ab}}{(1-x_{ab}^2)^{3/2}} \ , \\
 f_{ab}&=\frac{1}{\sqrt{1-x^2_{ab}}}+\frac{x_{ab}^2}{3(1-x_{ab}^2)^{3/2}} \ , \\
 g_{ab}&=\frac{1}{x_{ab}^2}\left[\frac{2-x_{ab}^2}{(1-x^2_{ab})^{3/2}}-2\frac{\arcsin(x_{ab})}{x_{ab}}\right] \ ,
\end{align}
all of them being functions of 
\begin{equation}
 x_{ab}=\sqrt{\frac{{\cal{A}}_{ab}^2}{{\cal{A}}_{aa}{\cal{A}}_{bb}}} \ . 
\end{equation}
Note that $0\leq x_{ab}\leq1$. These coefficients are all finite in the limit of weak correlation, that is, when $x_{ab}\approx0$; for the sake of numerical stability, they are calculated via their Taylor expansions for sufficiently small $x_{ab}$.
\newline
The above expressions simplify greatly when $a=b$:
\begin{equation}
 \left\langle\Theta_1\left|\frac{1}{r_a^2}\right|\Theta_2\right\rangle=2\frac{S}{{\cal{A}}_{aa}} \ ,
\end{equation}
\begin{equation}
 \left\langle\Theta_1\left|p_{ci}\frac{1}{r_a^2}p_{ci}\right|\Theta_2\right\rangle=4\frac{S}{{\cal{A}}_{aa}}\Bigg[3 \, T_{cc}-2 \, V_{1,ca}V_{2,ca}\Bigg] \ , 
\end{equation}
\begin{align}
 \left\langle\Theta_1\left|p_{ci}p_{dj}\frac{1}{r_a^2}p_{ci}p_{dj}\right|\Theta_2\right\rangle=8\frac{S}{{\cal{A}}_{aa}}&\Bigg[6 \, T_{cd}^2+9 \, T_{cc}T_{dd}+2(V_{1,ca}-V_{2,ca})(V_{1,da}-V_{2,da})T_{cd} \nonumber \\
 &-6 \, (V_{1,ca}V_{2,ca}T_{dd}+V_{1,da}V_{2,da}T_{cc})+8 \, V_{1,ca}V_{2,ca}V_{1,da}V_{2,da}\Bigg] \ .
\end{align}

\end{document}